\documentclass[reprint,twocolumn,amsmath,amssymb,aps,superscriptaddress,nofootinbib]{revtex4-2}

\makeatother
\makeatother
\usepackage{graphicx}
\usepackage{dcolumn}
\usepackage{bm}
\usepackage{graphicx}
\usepackage{amssymb}
\usepackage{epstopdf, epsfig}
\usepackage{yfonts}
\usepackage[colorlinks=true, linkcolor=blue, citecolor=blue, urlcolor=blue]{hyperref}
\usepackage{fontenc}
\usepackage{upgreek}
\usepackage{mathrsfs}
\usepackage{booktabs}
\usepackage{pifont}
\usepackage{amsmath}
\usepackage{bm}
\usepackage{wasysym}
\usepackage{caption}
\usepackage{subcaption}
\usepackage{euscript}
\usepackage{natbib}
\usepackage{lipsum}
\usepackage{xcolor}

\usepackage{orcidlink}

\usepackage{subcaption}
\usepackage{ragged2e}
\DeclareCaptionJustification{justified}{\justifying}
\newcommand{\x}[1]{\textcolor{black}{#1}}

\newcommand{\jfm}[1]{\textcolor{blue}{#1}}

\begin{document}

\title{On the effect of permeability on large wave formation \\ induced by abrupt depth transitions}

\author{Shern Kai Tan}
\affiliation{School of Civil and Environmental Engineering, Nanyang Technological University, Singapore}

\author{Zachary Quek\, \orcidlink{0009-0004-6188-2323}}
\affiliation{School of Civil and Environmental Engineering, Nanyang Technological University, Singapore}

\author{Shawn Quek\, \orcidlink{0009-0008-3711-3072}}
\affiliation{School of Civil and Environmental Engineering, Nanyang Technological University, Singapore}

\author{Jia Ling Koh}
\affiliation{School of Civil and Environmental Engineering, Nanyang Technological University, Singapore}

\author{Saulo Mendes\,\orcidlink{0000-0003-2395-781X}}
\email{saulo.mendes@ntu.edu.sg}
\affiliation{School of Civil and Environmental Engineering, Nanyang Technological University, Singapore}

\begin{abstract}
Abrupt depth transitions can amplify extreme-wave occurrence,
yet the influence of permeability on this process remains
largely unexplored. We combine laboratory experiments with an effective-depth model to investigate irregular waves propagating over impermeable and perforated submerged steps across a range of water depths and incident wave steepnesses. An open-area fraction of only 10\% substantially suppresses the local peak in excess kurtosis on the shallow side of the transition. This suppression is particularly pronounced for mildly nonlinear waves in relatively shallow water, where excess kurtosis can approach zero. Negative values develop farther downstream under breaking conditions. As incident wave steepness increases and breaking becomes dominant, the relative suppression weakens and a kurtosis peak persists over both steps. We interpret these observations using a volume-weighted effective depth that accounts for the additional water volume beneath the perforations and captures the observed trend in kurtosis reduction. These findings demonstrate that modest perforation affects extreme-wave statistics differently from bulk wave attenuation.
\end{abstract}

\maketitle

\section{Introduction}\label{sec:intro}

Perforated and permeable structures are used to modify wave reflection,
transmission and dissipation in harbour and coastal protection. The
perforated-wall caisson introduced by \citet{Jarlan1961} combines a
perforated front wall with an impermeable rear wall enclosing a water
chamber. Flow separation and eddy formation at the openings dissipate
energy, while chamber oscillations influence the reflected wave field
\citep{Marks1968,Suh2001,Huang2011}. Related permeable breakwaters and
screens modify the balance between reflection, transmission and
dissipation according to their geometry and the incident wave conditions
\citep{Sollitt1972,Yu1994,Losada1996,VanGent1995b}. For chambered
structures, the dependence of reflection on chamber width relative to
wavelength makes spectral bandwidth an important consideration in
hydraulic design \citep{Fugazza1992,Suh2001,Huang2011}. Modelling these responses requires an appropriate representation of flow
through the structure. Potential-flow formulations do not explicitly resolve flow
separation and the associated turbulent dissipation, but can
represent the resulting energy losses through empirical
pressure-loss conditions
\citep{LiLiu2006,Molin2011,Liu2024}. In coarse granular media, oscillatory
flow involves viscous, turbulent and inertial resistance, whose relative
contributions can introduce scale effects \citep{VanGent1995}. These
distinctions matter when interpreting experiments: the open-area fraction
describes the geometry of a perforated surface, whereas its hydraulic
response also depends on the pressure loss associated with flow through
the openings \citep{Molin2011,Liu2024}.

The engineering assessment of these structures addresses both hydraulic performance and
structural stability. Studies of armour stability include rubble-mound breakwaters
with berms and the rear sides of structures exposed to overtopping
\citep{VanGent2013,VanGentPozueta2004}. Hydraulic performance is commonly assessed through the wave
transmission coefficient, defined as the ratio of transmitted
to incident significant wave heights
\citep{DAngremond1996,VanderMeer2005,Briganti2003,Seabrook1998}. Moreover, the influence of perforation on transmission is also sensitive to the
internal geometry. Indeed, in the configurations examined by
\citet{VanGent2023}, a hollow perforated structure containing a solid
internal vertical screen achieved transmission comparable to that of
the tested impermeable and rubble-mound structures. 

Furthermore, nonlinear extreme waves can cause damaging events in coastal and
offshore environments \citep{Dysthe2008,Nikolkina2011,Onorato2013}.
A conventional statistical criterion based on rogue wave phenomenology is $H>2H_s$, where $H$ is an
individual wave height and $H_s$ is the significant wave height of the
local sea state \citep{Dysthe2008}. Assessing the occurrence of such
waves therefore requires information about the individual-wave
distribution in addition to $H_s$. Changes in the incident wave climate
provide a further motivation to examine a range of sea states.
Satellite analyses identify regional trends in wave height
\citep{Young2011,Young2019}, with tropical-cyclone-associated maximum significant wave
heights exhibiting an increasing trend over recent decades \citep{Shi2024}. Climate projections indicate
spatially varying changes in extreme significant wave heights and
directional spectra, with uncertainty arising from climate forcing,
model formulation and statistical estimation
\citep{Meucci2020,Lobeto2021,Lobeto2022,Morim2021,CasasPrat2024}.
Relating these sea-state projections to local extreme wave probabilities
additionally requires an account of how coastal wave transformation
changes the distribution of individual waves. 

\begin{figure*}
\centering
\includegraphics[scale=0.42]{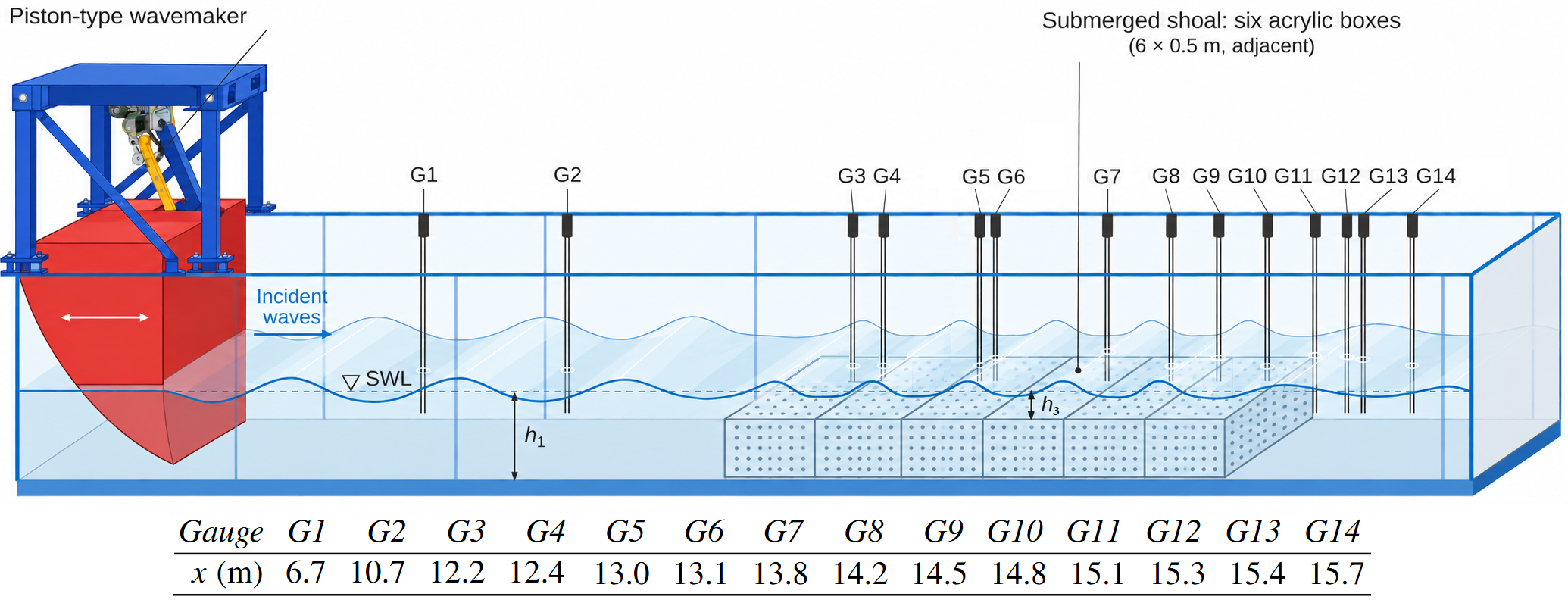}
\caption{Experimental setup of the wave flume with location of wave gauges and abrupt depth transitions (ADTs). The schematic illustrates the flume, the wavemaker paddle, and the arrangement of physical test components.}
\label{fig:SketchX}
\end{figure*}
Bathymetric variation can produce such changes even for a fixed incident sea state. Laboratory experiments by \citet{Trulsen2012}, see \citet{Chabchoub2023} for a review, demonstrated enhanced extreme-wave activity over non-uniform bathymetry in non-breaking regimes, while other forms of inhomogeneity feature similar deviations from Gaussian seas \citep{Onorato2011,Toffoli2013,Toffoli2015,Trulsen2018,Ducrozet2021,Benoit2023,Li2024currents,Chabchoub2025,Mendes2025}. Subsequent experimental and numerical studies showed that
waves crossing an abrupt depth transition can develop local maxima of
surface-elevation skewness and kurtosis on the shallow side,
accompanied by increased probabilities of extreme waves
\citep{Gramstad2013,Viotti2014,chabchoub2020,Bolles2019,Zhang2019,Trulsen2020,Adcock2020,Zhang2021}. Non-homogeneous statistical theories describe the evolution of wave-height exceedance and excess kurtosis during shoaling, accounting for slope effects, the saturation of rogue-wave amplification over steep shoals, and the weak dependence on shoaling length beyond half a peak wavelength under controlled slope and crest sea-state conditions \citep{Li2021a,Li2021b,Mendes2022,Mendes2023,Mendes2023b,Zhang2024}. Related theoretical developments extend to mean water-level variations and nonlinear shoaling coefficients over breakwaters of arbitrary slope \citep{Mendes2024a,Mendes2024b}. These findings highlight the engineering relevance of assessing local extreme-wave statistics alongside bulk wave transformation.

Wave breaking introduces a further dependence on incident conditions.
For regular waves over a permeable bed, \citet{Corvaro2010} found that
the wave height damping associated with permeability became less
pronounced when breaking occurred. Experiments and numerical studies
of perforated caissons likewise show that overtopping depends on
porosity, chamber geometry, freeboard and wave conditions
\citep{Liu2021ot}. These configuration-dependent hydraulic
responses motivate us to examine how permeability-induced energy losses and wave breaking
jointly affect the higher-order wave statistics over a perforated step, since the amplification of extreme wave statistics over
a vertical step approaches that obtained over sufficiently
steep slopes \citep{Adcock2020,Adcock2021c,Mendes2022}. Breaking also modifies the statistical amplification associated with
shoaling, as experiments and finite-amplitude theory for a symmetrical
breakwater show that excess kurtosis can decrease after reaching a
maximum while substantial positive excess kurtosis persists
\citep{Mendes2026energetics}. Laboratory investigations and
distribution models for intermediate and shallow water further
demonstrate the importance of nonlinear and breaking effects for
crest-height and wave-height exceedance
\citep{Karmpadakis2020,Karmpadakis2022,Karmpadakis2022b}. Thus, breaking can limit
amplification without eliminating the departure from Gaussian
surface-elevation statistics.

\begin{table*}
  \centering
\begin{tabular}{rrrrrrrrrrrrr}    
\toprule
\emph{Run} & \emph{$k_{p1}h_{1}$} &  \emph{$k_{p3}h_{3}$}  &  \emph{$k_{p1}H_{s1}$}  & \emph{$k_{p3}H_{s3}$} &   \emph{$H_{s1}$} (m)  &   \emph{$H_{s3}$} (m) &  \emph{$h_{1}$} (m) &  \emph{$h_{3}$} (m)  &  \emph{$  \frac{H_{s1}}{h_{1}} $}&  \emph{$ \frac{H_{s3}}{h_{3}} $}  \\
\midrule
A  & 1.60 & 0.85 & 0.14 & 0.18  & 0.028 & 0.027 & 0.30 & 0.13 & 0.09 & 0.21 \\
B  & 1.60 & 0.85 & 0.21 & 0.26  & 0.041 & 0.040 & 0.30 & 0.13 & 0.13 & 0.31 \\
C  & 1.20 & 0.70 & 0.16 & 0.22  & 0.041 & 0.041 & 0.30 & 0.13 & 0.14 & 0.32 \\
D  & 1.60 & 0.85 & 0.27 & 0.34  & 0.053 & 0.051 & 0.30 & 0.13 & 0.17 & 0.39 \\
E  & 1.60 & 0.85 & 0.42 & 0.48  & 0.080 & 0.072 & 0.30 & 0.13 & 0.27 & 0.55 \\
F  & 1.60 & 0.85 & 0.49 & 0.54  & 0.094 & 0.080 & 0.30 & 0.13 & 0.31 & 0.62 \\
\midrule
\end{tabular}
\caption{Summary of the experimental conditions (rounded up), averaged over realizations of 1,000 waves, measured before the step at gauge G1 , (pre-step, offshore) and at the first gauge on the shallow platform G3. The same offshore wave conditions were repeated for three water-depth configurations: $(h_1 = 0.35, h_3 = 0.18)$, $(h_1 = 0.40, h_3 = 0.23)$, and $(h_1 = 0.45, h_3 = 0.28)$.} 
\label{tab:1}
\end{table*}
These considerations motivate a direct comparison of free-surface statistics
over impermeable and perforated abrupt depth transitions. In particular, we seek understanding of whether changes in significant wave height alone can establish if perforation suppresses a local excess-kurtosis maximum or modifies the exceedance
probability of unusually large waves. The dependence of these responses on water depth and
incident steepness is central to interpreting the role of
permeability as wave nonlinearity increases. Here, we combine laboratory experiments with an effective-depth model to investigate irregular waves propagating over impermeable and
perforated submerged steps across a range of water depths and incident
wave steepnesses. We assess the spatial evolution of significant wave
height and excess kurtosis and examine the implications for large-wave
exceedance probabilities. The objective
is to determine how a modest open-area fraction modifies the local
extreme-wave statistics generated by an abrupt depth transition and
how these changes are related to the bulk wave attenuation.

\section{Experimental Setup}\label{sec:experiment}

The present experiments reproduce a shallow horizontal section followed by an abrupt depth transition, as illustrated in \jfm{figure} \ref{fig:SketchX}. A vertical step is adopted instead of a finite slope because the amplification of extreme-wave statistics increases with slope steepness and approaches a saturated response for sufficiently abrupt transitions, such that a vertical step provides a representative limiting configuration \citep{Adcock2021c,Mendes2022,Mendes2023b}. The experimental arrangement consists of six adjacent acrylic boxes installed at bed level in the central part of the flume, each measuring 0.5 m in length and together forming a 3 m long shallow platform extending from $x=11.8$ m to $x+\Delta x=14.8$ m. \x{Fourteen} wave gauges are distributed along the flume to record free-surface elevations, with $h_1$ and $h_3$ denoting the principal water depths considered in the analysis; gauges G3--G10 are located within the shallower region and therefore resolve the spatial evolution of the wave field across and downstream of the abrupt transition. The flume has a total length of 35 m, of which 32.8 m lies downstream of the wavemaker, while the final 8 m consists of a smooth sloping beach with $\nabla h \approx 1/18$, of which the final 2 m is covered with sponge material to further reduce wave reflections.

Irregular waves are generated using a JONSWAP spectrum with peak-enhancement factor $\gamma=7$ (corresponding to a relatively narrow-banded and strongly peaked sea state),
\begin{equation}
\label{eq:jonswap}
  S(f)=\frac{\mathcal{E}{g}^2}{\left(2\pi\right)^4}\frac{1}{f^5}\exp{\left[-\frac{5}{4}\left(\frac{f_p}{f}\right)^4\right]}\gamma^{\exp{\left[-\frac{\left(f-f_p\right)^2}{2\left(\delta f_p\right)^2}\right]}} \quad ,
\end{equation}
where $f_p=1/T_p$ denotes the spectral peak frequency, $\mathcal{E}$ the spectral energy parameter, and $\delta$ the width parameter, $\delta=0.07$ for $f<f_p$ and $\delta=0.09$ for $f\geq f_p$. The significant wave height $H_s = 4\sqrt{m_0}$ under the narrow-band linear-wave approximation is computed directly from the JONSWAP spectral shape $m_0  = \int_{0}^{\infty} S(f) df$. This value for the peak-enhancement factor lies at the upper end of the conventional JONSWAP range and is representative of sharply peaked fetch-limited or storm spectra that can occur in energetic ocean conditions. Its use here deliberately enhances the sensitivity of the experiment to large-wave and higher-order statistics, while the imposition of the same incident spectrum on the impermeable and perforated configurations preserves a consistent comparison of the permeability effect. The choice is also conservative with respect to spectral bandwidth: finite bandwidth is known to moderate extreme-wave statistics \citep{Higgins1980}, and recent laboratory experiments by \citet{Karmpadakis2022} show that increasing spectral bandwidth reduces the largest normalized wave heights, with narrow-banded seas producing a distinctly heavier upper tail before breaking becomes dominant. 

The experimental conditions are described in \jfm{table} \ref{tab:1} and span a systematic progression in nonlinearity, most clearly characterized by the shallow-side relative wave height $H_{s3}/h_3=(0.21,\,0.31,\,0.32,\,0.39,\,0.55,\,0.62)$ for cases A--F, respectively. Case A therefore provides an approximately linear, non-breaking reference, cases B-C represent weakly nonlinear conditions and D occupies a strongly nonlinear regime, with incipient depth-limitation becoming possible albeit very rarely. Cases E and F, for which $H_{s3}/h_3\gtrsim0.55$, are increasingly controlled by depth-induced breaking. This progression is accompanied by an increase in local steepness from $k_{p3}H_{s3}=0.180$ in case A to approximately $0.48$--$0.54$ in E--F. $H_s$ itself changes little across the abrupt transition in the milder cases (A-D) and decreases in the steepest ones. The behaviour of the former (A-D) follows naturally from linear shoaling theory \citep{Eagleson1956,BMei2005}: for conserved wave-energy flux the significant wave height $H_s$ varies approximately according to the shoaling coefficient $K_s\simeq(C_{g1}/C_{g3})^{1/2}$, which remains close to unity over the present intermediate-depth range, whereas the dispersion relation requires $k_p$ to increase substantially as the water depth decreases. Thus, the wavelength shortens much more strongly than the wave height grows, causing $k_pH_s$ to increase even when $H_s$ remains nearly unchanged. For the abrupt step, the weak variation of $H_s$ is however assisted by reflection and, at larger $H_s/h$, by breaking. Following the step-scattering formulation discussed by \citet{BMei2005}, finite-depth modal estimates give amplitude-reflection coefficients of approximately $15$--$20\%$ across all configurations of $(h_1, h_3)$.

\begin{figure*}
\centering
\includegraphics[width=0.9\textwidth]{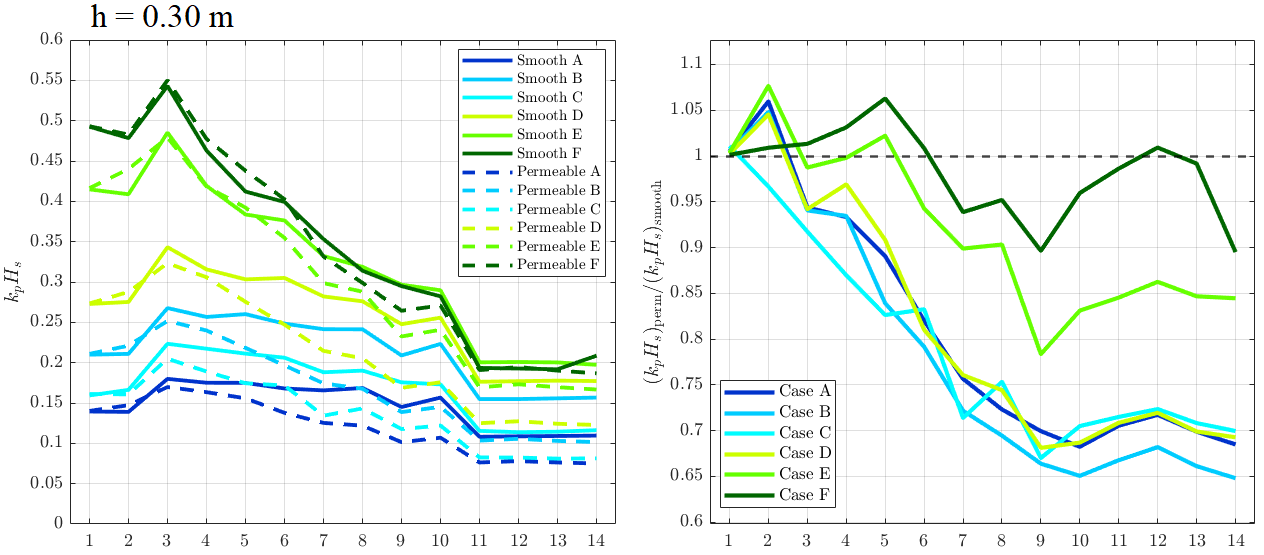}
\includegraphics[width=0.9\textwidth]{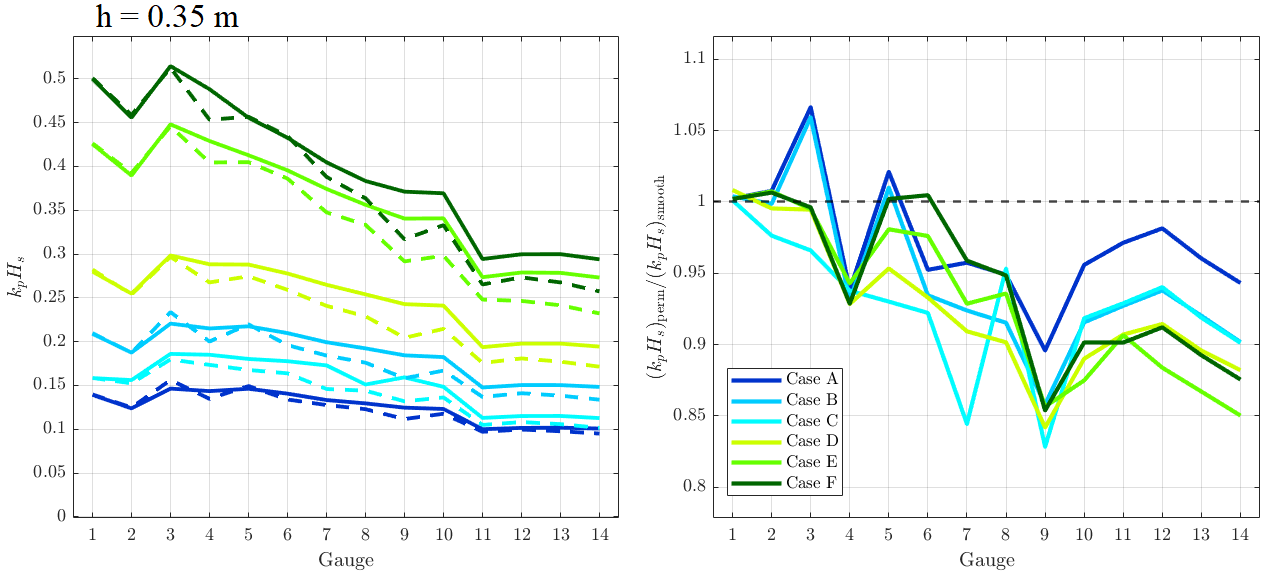}
\caption{Evolution of wave steepness $k_pH_s$ (left) and the permeable-to-smooth steepness ratio (right) for cases A--F at upstream depths $h_1=0.30$ m (top) and $0.35$ m (bottom).
Solid and dashed curves represent smooth and permeable steps, respectively, with permeable $H_s$ normalized to the smooth case at Gauge 1.}
\label{fig:KpHsALLplots}
\end{figure*}
\begin{figure*}
  \centering
  \includegraphics[width=0.94\textwidth]{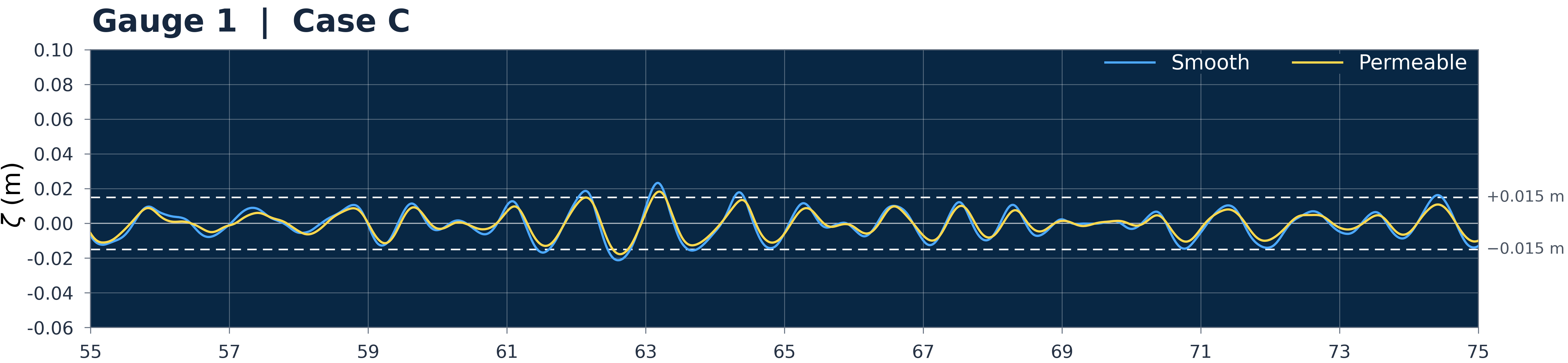}
  \includegraphics[width=0.94\textwidth]{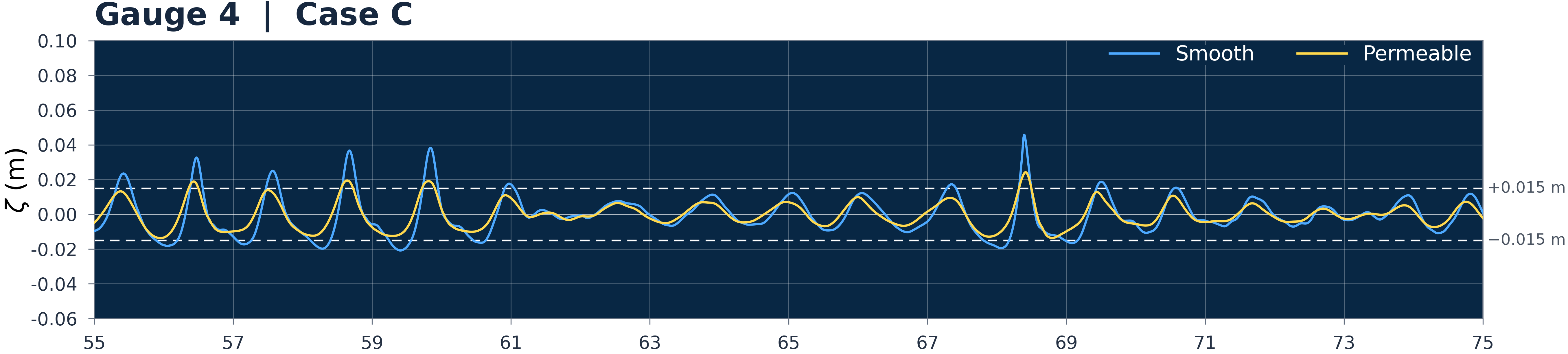}
  \includegraphics[width=0.94\textwidth]{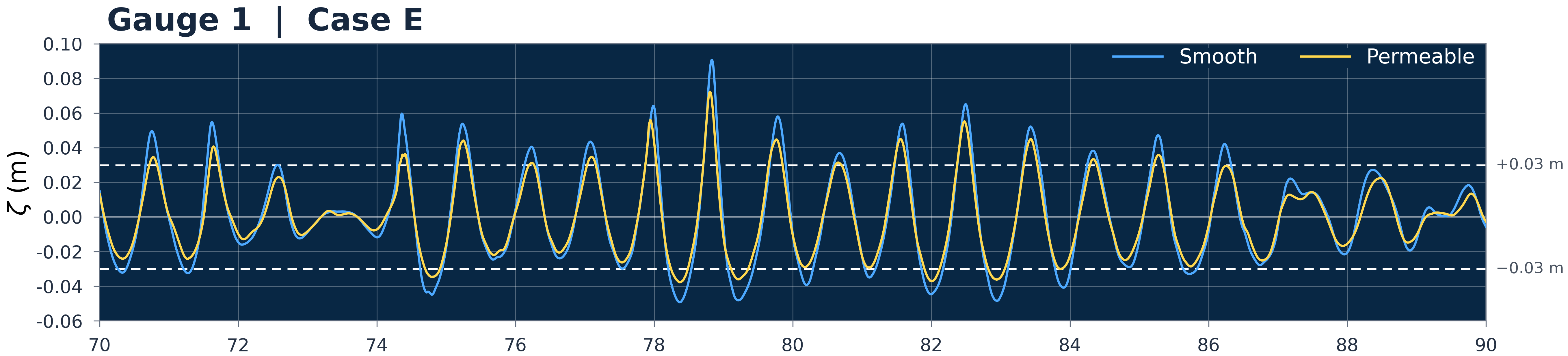}
  \includegraphics[width=0.94\textwidth]{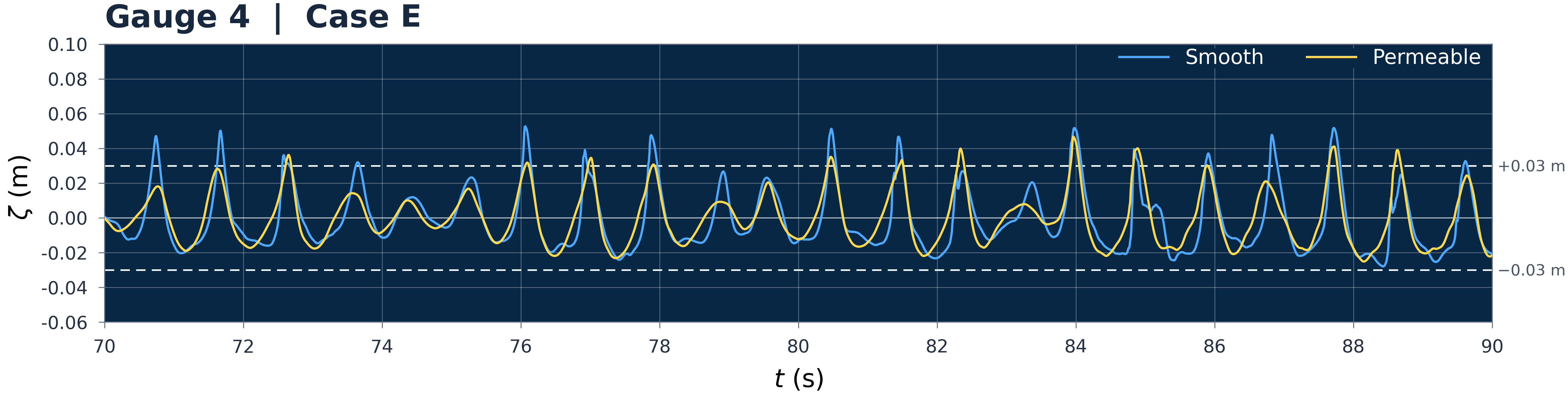}
  \caption{Selected short time series for dispersive (case C) and breaking (case E) wave fields. Dashed lines delineate the symmetric upper and lower bounds for the root-mean-square wave height $(H_{rms} \approx H_s/\sqrt{2})$ in the first hundred seconds (not in the entire time series) of the smooth setup and at Gauge G1. Extreme waves (much larger than the $H_s$ of the full time series, see \jfm{table} \ref{tab:1}) can be easily spotted at G4 ($H \approx 7$ cm) of case C due to shoaling, whereas the extreme wave at G1 ($H \approx 14$ cm) of case E disappears at G4 due to wave breaking.}
  \label{fig:timeseries}
\end{figure*}
As shown in \jfm{figure} \ref{fig:KpHsALLplots}, at $h_1=0.30\,\mathrm{m}$ permeability produces a clear reduction in $H_s$ and consequently in the wave steepness $k_pH_s$, as expected from energy dissipation. However, this attenuation becomes less pronounced for cases E and F, where wave breaking dominates. These are the only cases for which the permeable-to-smooth steepness ratio exceeds unity at certain gauges, before decreasing farther downstream while remaining relatively close to unity. This seemingly counterintuitive behaviour may arise because permeability dissipates wave energy before the onset of breaking, thereby delaying or suppressing breaking in the permeable configuration. In contrast, waves propagating over the smooth step reach the breaking threshold and experience stronger subsequent dissipation, potentially resulting in smaller downstream values of $H_s$. At $h_1=0.35\,\mathrm{m}$, the relative wave height $H_s/h$ is approximately $15\%$ smaller for comparable incident conditions, reducing the occurrence of breaking and preventing the ratios for cases E and F from exceeding unity. Although increasing $H_s/h$ generally weakens the attenuation attributable to permeability, the overall reduction in wave steepness decreases from approximately $30\%$ at $h_1=0.30\,\mathrm{m}$ to only $10\%$ at $h_1=0.35\,\mathrm{m}$. These results suggest that the effectiveness of permeability-induced damping diminishes rapidly with increasing water depth over the range investigated.

\begin{figure*}
  \centering
  \includegraphics[width=\textwidth]{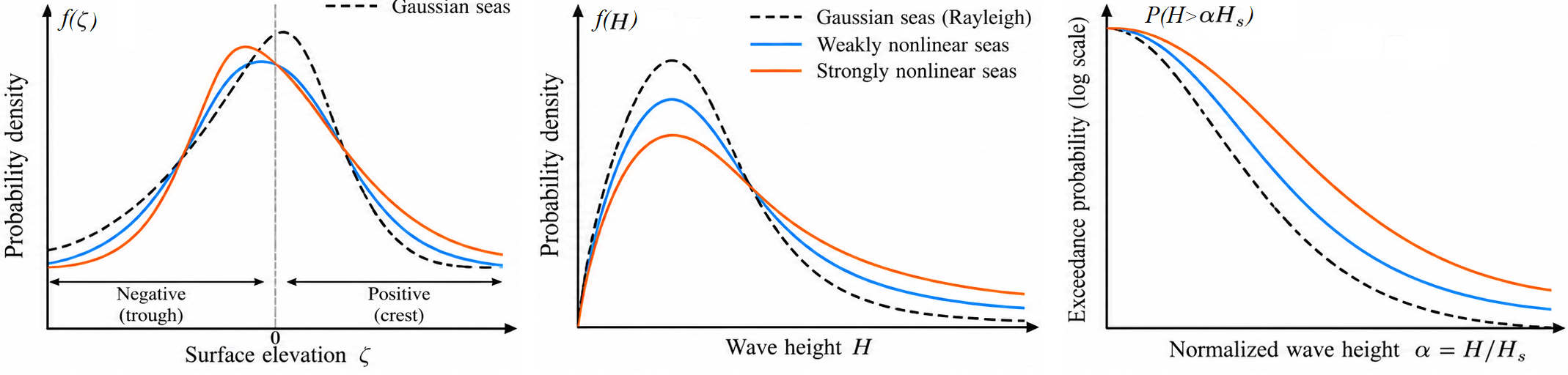}
  \caption{Qualitative illustration of major wave statistics measures in Gaussian and non-Gaussian conditions.}
  \label{fig:SketchX3}
\end{figure*}
The evolution of wave steepness $k_pH_s$ in \jfm{figure} \ref{fig:KpHsALLplots} reflects the combined effects of shoaling, reflection, permeability-induced dissipation and, for sufficiently steep waves, depth-induced breaking. Unlike an impermeable step, a perforated structure allows oscillatory flow through its openings, introducing additional hydraulic resistance and associated energy losses \citep{Sollitt1972,Huang2011}. Classical porous-bed theories describe the resulting wave attenuation through the spatial decay of wave amplitude \citep{Putnam1949,Reid1957}, although their quantitative predictions cannot be directly transferred to a perforated submerged step. Laboratory measurements over permeable seabeds by \citet{Corvaro2010} reported reductions in significant wave height of approximately $20$--$30\%$, with attenuation depending on the thickness and longitudinal extent of the porous layer. Importantly, these experiments also demonstrated that the relative contribution of porous dissipation diminishes once wave breaking dominates the energy budget. The dependence of reflection, transmission and energy dissipation on permeability and bathymetric geometry has likewise been examined through mild-slope and Boussinesq-type models \citep{Cruz1997,Silva2002,Li2026}. Empirical studies of low-crested and submerged coastal structures further demonstrate that wave-height transmission depends on crest freeboard, structure width and internal geometry, with differences between permeable and impermeable configurations varying according to the particular structure \citep{DAngremond1996,VanderMeer2005,VanGent2023}. These findings provide a physical context for the experimental results in \jfm{figure} \ref{fig:KpHsALLplots}. At $h_1=0.30\,\mathrm{m}$, the permeable-to-smooth steepness ratio decreases substantially downstream of the abrupt depth transition, particularly for cases A--D, reaching reductions of approximately $25$--$35\%$. In contrast, for the steeper cases E and F, the relative attenuation is considerably weaker, and the ratio occasionally exceeds unity at individual gauges. This behaviour may arise because permeability-induced dissipation reduces the wave height before the onset of breaking, potentially delaying or suppressing breaking over the perforated step, whereas the corresponding impermeable configuration experiences stronger breaking-induced dissipation. Consequently, the downstream difference in $H_s$ may narrow or even reverse locally. At the greater offshore depth $h_1=0.35\,\mathrm{m}$, permeability-induced attenuation is generally smaller, typically of order $10\%$, consistent with the reduced influence of the perforations over the investigated depth range. Overall, the results indicate that permeability contributes most clearly to wave attenuation under non-breaking and mildly nonlinear conditions, while its relative influence decreases as depth-induced breaking becomes the dominant dissipative mechanism.

The time series in \jfm{figure} \ref{fig:timeseries} provide a complementary illustration of the competition between permeability-induced attenuation, nonlinear wave amplification and depth-induced breaking discussed in \jfm{figure} \ref{fig:KpHsALLplots}. For the mildly nonlinear case C, the incident wave fields at G1 are nearly identical, whereas the smooth step produces isolated large waves at G4, with individual heights reaching approximately $7\,\mathrm{cm}$, which are substantially reduced by permeability. This suggests that perforations suppress the local amplification of unusually large waves beyond their effect on the significant wave height. In contrast, the steeper case E already exhibits extreme waves offshore, including an individual wave of approximately $14\,\mathrm{cm}$ at G1, which disappears at G4, consistent with depth-induced breaking. The differences between smooth and permeable wave fields consequently become less pronounced, as breaking increasingly controls the local wave amplitudes. These observations illustrate that permeability can strongly suppress the formation of large waves under mildly nonlinear conditions, whereas its relative influence weakens when breaking dominates.

\section{Effective Permeable Theory for Wave Statistics}
\label{sec:perforation-kurtosis}

In this section we investigate through an effective theory how perforations on all surfaces of a step transition (the permeability thereof) modulate large waves and decrease extreme wave statistics. 

\begin{figure*}
  \centering
  \includegraphics[width=\textwidth]{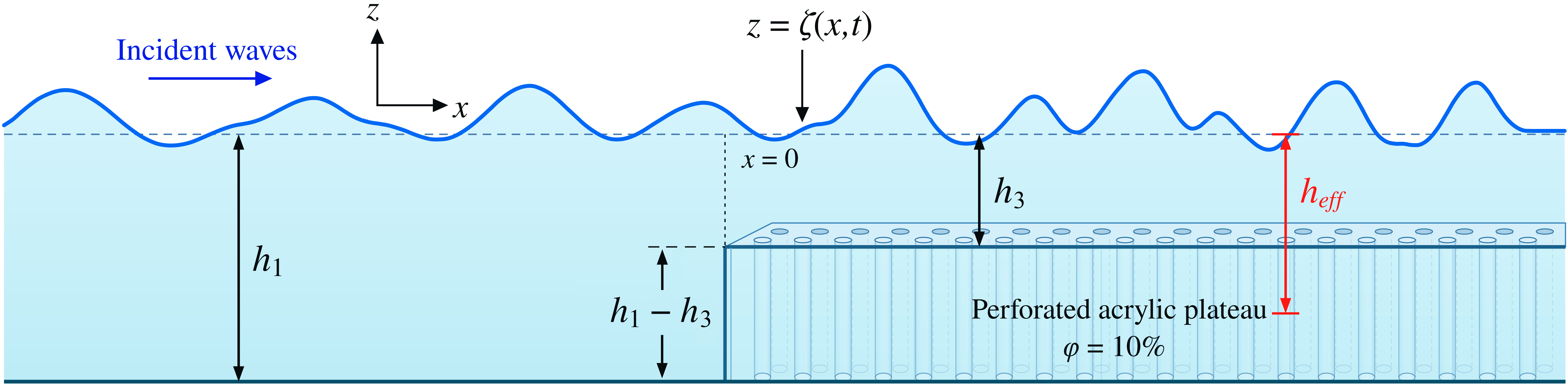}
  \caption{Schematic of a perforated step.  Offshore depth $h_1$ (gauge~1) is reduced to the plateau depth $h_3$ (gauge~3).  A surface-area fraction $\varphi=10\,\%$ remains open, so that portion of the wave volume continues to occupy the original depth $h_1$.}
  \label{fig:SketchX2}
\end{figure*}
The classical statistical description of irregular gravity waves follows \citet{Higgins1952}. For a linear, narrow-banded random wave field composed of many harmonic components with independent phases, the free-surface elevation $\zeta$ is Gaussian distributed. Taking the still-water level as the mean, $\mathbb{E}[\zeta]=0$, and recalling that its variance is the zeroth spectral moment $m_0=\mathbb{E}[\zeta^2]$, the probability density of $\zeta$ is (see \jfm{figure} \ref{fig:SketchX3})
\begin{equation}
f(\zeta)
=
\frac{1}{\sqrt{2\pi m_0}}
\exp\!\left(-\frac{\zeta^2}{2m_0}\right).
\label{eq:gaussian_zeta}
\end{equation}
Here, $\mathbb{E}[\zeta^2]=m_0$ and $\mathbb{E}[\cdot]$ denotes the expected value of a random variable $X$,
\begin{equation}
\mathbb{E}[X]
=
\int_{-\infty}^{\infty}
X\,p(X)\,\mathrm{d}X .
\label{eq:expected_value}
\end{equation}
For the corresponding narrow-banded Gaussian sea, the individual wave height $H$ follows the Rayleigh distribution \citep{Higgins1952,BMassel2017}:
\begin{equation}
f(H)=\frac{H}{4m_0}\exp\!\left(-\frac{H^2}{8m_0}\right)=
\frac{4H}{H_s^2}\exp\!\left[-2\left(\frac{H}{H_s}\right)^2\right] \,\, .
\label{eq:rayleigh_height}
\end{equation}
Equivalently, introducing $\alpha=H/H_s$,
\begin{equation}
f(\alpha)=4\alpha\,\exp(-2\alpha^2),
\qquad
\mathbb{P}(H>\alpha H_s)=\exp(-2\alpha^2) \, ,
\label{eq:rayleigh_normalized}
\end{equation}
where $\mathbb{P}(\alpha)$ is the wave height exceedance probability. Departures from Gaussian free-surface statistics are conveniently measured through the normalized fourth central moment,
\begin{equation}
\kappa_4
=
\frac{
\mathbb{E}\!\left[
\left(\zeta-\mathbb{E}[\zeta]\right)^4
\right]}
{
\mathbb{E}\!\left[
\left(\zeta-\mathbb{E}[\zeta]\right)^2
\right]^2
},
\label{eq:kurtosis}
\end{equation}
which, since $\mathbb{E}[\zeta]=0$ and $\mathbb{E}[\zeta^2]=m_0$, reduces to
\begin{equation}
\kappa_4
=
\frac{\mathbb{E}[\zeta^4]}{m_0^2}.
\end{equation}
For a Gaussian process $\kappa_4=3$, and the excess kurtosis is therefore
\begin{equation}
\mu_4
\equiv
\kappa_4-3
=
\frac{\mathbb{E}[\zeta^4]}{m_0^2}-3.
\label{eq:excess_kurtosis}
\end{equation}
Hence $\mu_4=0$ defines the Gaussian reference state, whereas $\mu_4>0$ corresponds to heavier-tailed free-surface distributions. Weakly nonlinear seas depart perturbatively from the Gaussian--Rayleigh description through bound harmonics, skewness and excess kurtosis, for which Gram--Charlier-type expansions (GC) provide a natural statistical approximation \citep{Janssen2006a}. Following \citet{Mendes2023}, the amplification of the exceedance probability of waves with height $H = \alpha H_s$ relative to the Rayleigh distribution is given by:
\begin{equation}
\mathscr{P}(\alpha) \equiv \frac{\mathbb{P}_{\alpha,\mu_4}}{\mathbb{P}_\alpha}
\approx
1 + \mu_4 \cdot \frac{\alpha^2}{32}\left(10\alpha^4 - 14\alpha^2 - 31\right) \,\, , \forall \, \alpha \gtrsim 2 \,\, .
\label{eq:mendes32}
\end{equation}
For a rapid depth transition of small-amplitude waves (non-breaking), the leading local contribution to the excess kurtosis of the free-surface elevation is given by \citep{Zhang2024,Zhang2026},
\begin{equation}
  \mu_4 \;\approx\; 20\pi^2 \left(\frac{\varepsilon}{k_p h}\right)^{\!2} \,\, , \,\, \varepsilon \approx \frac{\sqrt{2}}{\pi} k_p H_s \,\, ,
  \label{eq:mendes}
\end{equation}
where $\varepsilon$ is the wave steepness and $\Lambda=k_p h$ is the relative water depth.

\subsection{Volume-weighted effective depth}
\label{sec:heff}

Consider a step that drops the still-water depth from the offshore value $h_1$ (gauge~1) to the plateau value $h_3$ (gauge~3). This is a particularly effective description for the setup of our experimental campaigns, as described in \jfm{figure} \ref{fig:SketchX2}: atop the abrupt depth transition the water quickly oscillates between $h_1$ and $h_3$ in a rather turbulent manner, and thus swiftly changes integral properties between the offshore and otherwise smooth shallow regions. These changes can be represented, at leading order, by a smooth step transition with effective depth that is approximately the average between the offshore and shallow water conditions. We assume that the effects of this turbulent transition over distances shorter than a wavelength\x{, such as the latency of peak excess kurtosis \citep{Adcock2020} at about half a wavelength,} following the step transition are small compared to the direct consequences of the effective water depth \x{on wave statistics}. The structure occupying the step is perforated over a surface-area fraction $\varphi=0.10$ (i.e.\ 10\,\% open)\footnote{$\sum \, Area_{hole} = 960\, \textrm{holes} \times \, \pi \, (0.3 \textrm{cm})^2 = 271.43 \textrm{cm}^2$, whilst each acrylic box has a surface area of $54 \textrm{cm} \times 50 \textrm{cm} = 2,700 \textrm{cm}^2$. Thus, the perforated area amounts to 10.05\%.}. Through the openings the water column still extends down to the original bed, so a fraction $\varphi$ of the wave volume continues to occupy depth $h_1$ while the complementary fraction $1-\varphi$ occupies only $h_3$. The volume-weighted still-water depth felt by the wave field on the plateau is therefore
\begin{equation}
  h_{\mathrm{eff}}
  \;=\;
  (1-\varphi)\,h_3+\varphi\,h_1
  \;=\;
  0.9\,h_3+0.1\,h_1.
  \label{eq:heff}
\end{equation}
Factoring out the plateau depth yields the equivalent forms
\begin{align}
  h_{\mathrm{eff}}
  &=
  0.9\,h_3\Biggl(1+\frac{0.1\,h_1}{0.9\,h_3}\Biggr)
  \;=\;
  0.9\,h_3\Biggl(1+\frac{h_1}{9h_3}\Biggr),
  \label{eq:heff-fact}\\[4pt]
 \mathscr{H}  &= \frac{h_{\mathrm{eff}}}{h_3} = \frac{9}{10}+\frac{1}{10}\frac{h_1}{h_3} \equiv 1 + \frac{(r-1)}{10} \, ,
  \label{eq:heff-h3}
\end{align}
where $r = h_1/h_3$ is the ratio of offshore to shallow water depths.
Consequently any mechanism that replaces the plateau depth $h_3$ by a larger effective depth reduces $\mu_4$ according to
\begin{equation}
  \frac{\mu_{4,\mathrm{eff}}}{\mu_{4,3}}
  \;=\;
  \left(\frac{\varepsilon_{\mathrm{eff}}}{\varepsilon_3}\right)^{\!2}
  \left(\frac{k_3 h_3}{k_{\mathrm{eff}}\,h_{\mathrm{eff}}}\right)^{\!2}.
  \label{eq:ratio}
\end{equation}
If we neglect minor stochastic effects \citep{Mendes2026energetics} due to WKB approximation \citep{Meyer1979,White1999,BMei2005,Bautista2011}, slope-dependent mild-slope equations \citep{Chamberlain1995,Porter2003,Porter2020}, we may use $k_{eff} h_{eff} \approx k_3 h_{eff}$, and our kurtosis damping coefficient can be simplified to:
\begin{figure*}
\hspace{-0.5cm}
  \includegraphics[width=1.02\textwidth]{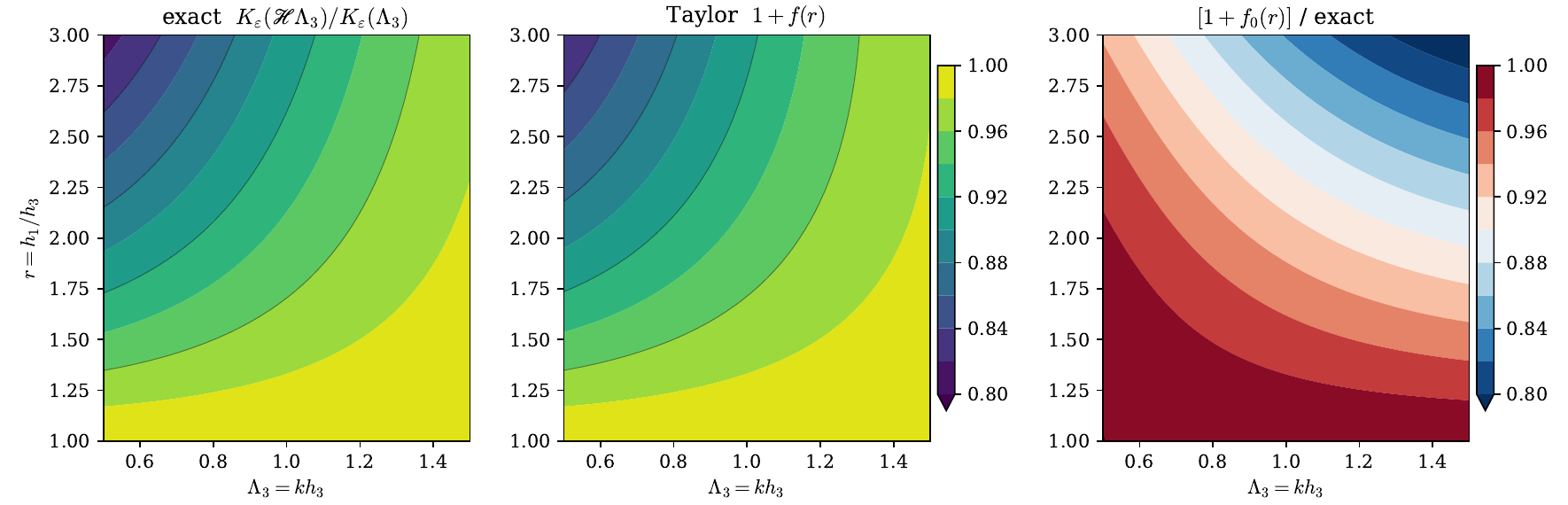}
  \caption{Comparison of the exact wave-steepness shoaling correction $K_\varepsilon(\mathscr{H}\Lambda_3)/K_\varepsilon(\Lambda_3)$ (left) with its second-order Taylor approximation $1+f(r)$ (middle), where $\Lambda_3=k_ph_3$, $r=h_1/h_3$, and $\mathscr{H}=1+0.1(r-1)$ for an open-area fraction of 10\%. The right panel shows the ratio of the first-order approximation $1+f_0(r)$ to the exact correction, quantifying the accuracy of the simplified theoretical model across relative water depths and depth-transition ratios.}
  \label{fig:decay-curves}
\end{figure*}
\begin{equation}
  \mathscr{U} \equiv \frac{\mu_{4,\mathrm{eff}}}{\mu_{4,3}}
  \;=\;
  \frac{1}{\mathscr{H}^2} \left(\frac{\varepsilon_{\mathrm{eff}}}{\varepsilon_3}\right)^{\!2}.
  \label{eq:ratio2}
\end{equation}
On the other hand, local wave steepness itself depends on the relative water depth, due to the process of shoaling \citep{Eagleson1956}.  The appropriate correction is the steepness shoaling coefficient $K_\varepsilon$, which is a function of the relative depth $\Lambda$ alone, to first-order approximation \citep{Holthuijsen2007}:
\begin{equation}
  K_\varepsilon(\Lambda)
  \;=\;
  \frac{\varepsilon}{\varepsilon_0}
  \;=\;
  \frac{1}{\tanh\Lambda}
  \Biggl[
    \frac{2\cosh^2\Lambda}{2\Lambda+\sinh 2\Lambda}
  \Biggr]^{1/2},
  \label{eq:Keps}
\end{equation}
The ratio of effective (permeable) to solid-step wave steepness within a wavelength from the depth transition is therefore (for instance at gauges G3-G5),
\begin{equation}
  \frac{\varepsilon_{\mathrm{eff}}}{\varepsilon_3}
  \;=\;
  \frac{K_\varepsilon(\Lambda_{\mathrm{eff}})}{K_\varepsilon(\Lambda_3)}.
  \label{eq:eps-ratio}
\end{equation}
As in the change in relative water depth of eqs.~(\ref{eq:ratio}-\ref{eq:ratio2}), we neglect minor effects on $k_{p \, , \, \mathrm{eff}}/k_{p3}$ for the wave steepness in eq.~(\ref{eq:eps-ratio}). Ergo,
\begin{equation}
  \frac{K_\varepsilon(\Lambda_{\mathrm{eff}})}{K_\varepsilon(\Lambda_3)} \approx \frac{K_\varepsilon(\mathscr{H}\Lambda_3)}{K_\varepsilon(\Lambda_3)}
  \;=\;
  1+f(r \, \x{, \, \Lambda_3}),
  \label{eq:one-plus-f}
\end{equation}
where $f(r)$ is the sought function to materialize a kurtosis damping coefficient dependent on $r$. The departure from unity is obtained by a Taylor expansion of $K_\varepsilon$ about $\Lambda_3$.  The argument of the numerator is displaced from the argument of the denominator by
\begin{equation}
  \delta
  \;=\;
  \mathscr{H}\Lambda_3-\Lambda_3
  \;=\;
  0.1(r-1)\,\Lambda_3.
  \label{eq:displacement}
\end{equation}
Expanding to second order in the displacement,
\begin{align}
  K_\varepsilon(\Lambda_3+\delta)
  &=
  K_\varepsilon(\Lambda_3)
  +\delta\,K_\varepsilon'(\Lambda_3)
  +\frac12\delta^2\,K_\varepsilon''(\Lambda_3)
  +O(\delta^3)
  \nonumber\\
  &=
  K_\varepsilon(\Lambda_3)
  \Biggl[
    1
    +\delta\frac{K_\varepsilon'}{K_\varepsilon}
    +\frac12\delta^2\frac{K_\varepsilon''}{K_\varepsilon}
  \Biggr]
  +O(\delta^3) \,\, ,
  \label{eq:Taylor2}
\end{align}
where all derivatives are evaluated at $\Lambda_3$, while division by $K_\varepsilon(\Lambda_3)$ therefore identifies,
\begin{figure*}
\hspace{-0.3cm}
\includegraphics[width=1.02\textwidth]{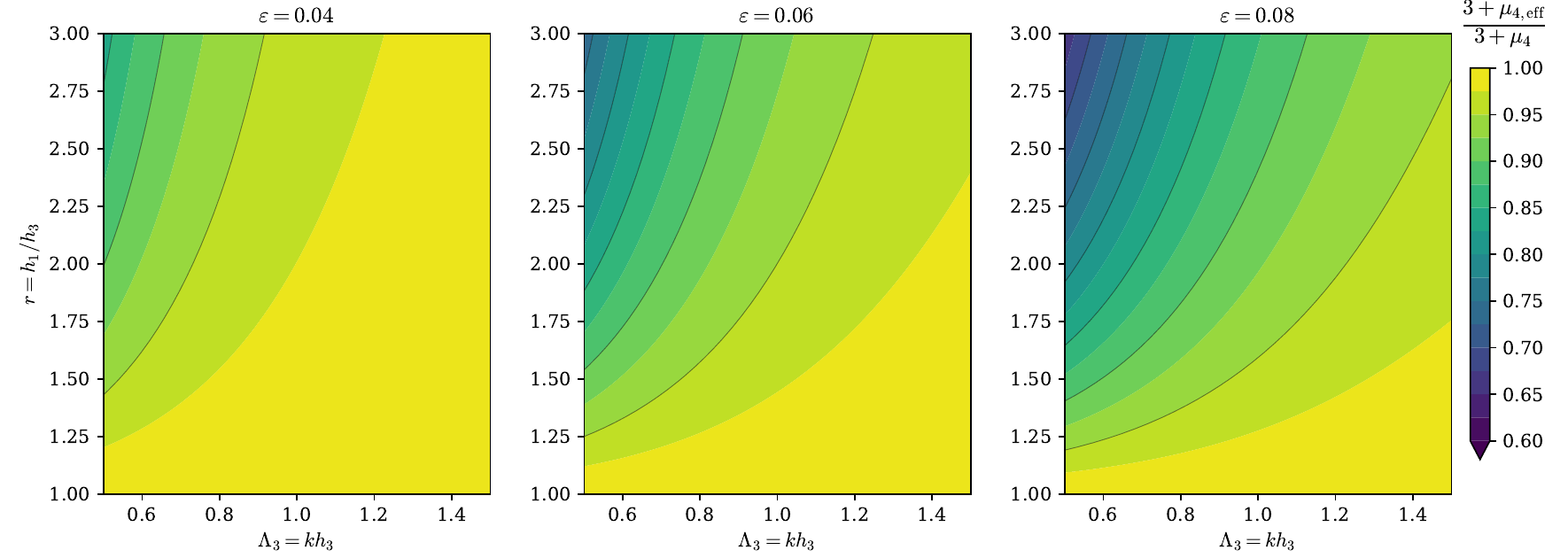}
\caption{Theoretical prediction of the permeable-to-smooth ratio of total surface-elevation kurtosis, $\mathcal{U}^{\dagger}=(3+\mu_{4,\mathrm{eff}})/(3+\mu_4)$, as a function of relative water depth $\Lambda_3=k_ph_3$ and depth ratio $r=h_1/h_3$, for incident wave steepnesses $\varepsilon=0.04$ (left), $0.06$ (middle), and $0.08$ (right). The predictions follow the effective-depth model of eqs.~(\ref{eq:Deps}-\ref{eq:mu4-ratio}), assuming an open-area fraction of 10\%. Kurtosis suppression becomes more pronounced with increasing incident steepness and depth contrast, particularly in relatively shallow water.}
  \label{fig:decay-curves2}
\end{figure*}
\begin{figure*}
\hspace{-0.3cm}
\centering
  \includegraphics[width=0.96\textwidth]{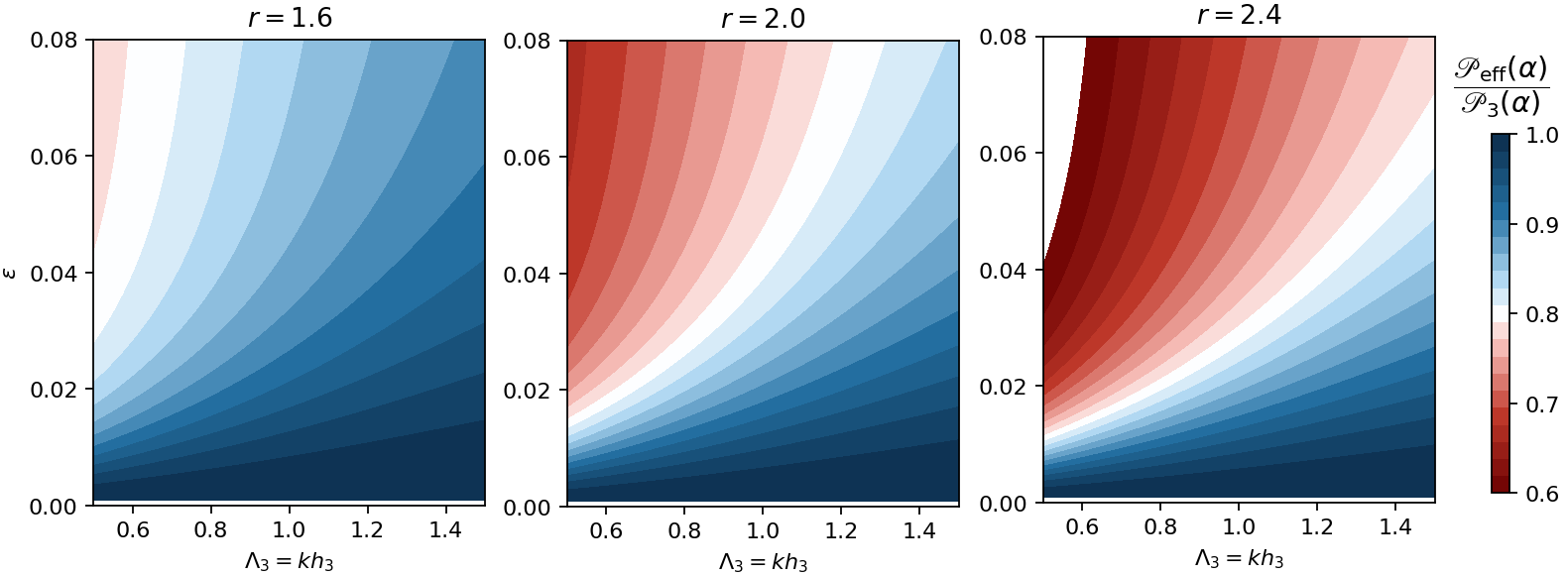}
  \caption{Model of the damping of wave height exceedance probability for extreme $\alpha = 2$ waves based on eq.~(\ref{eq:P-ratio}) as a function of wave steepness and relative water depth, with fixed ratio $r$ corresponding to values approximately equivalent to offshore water depths of $h_1 = ( 0.45, 0.35, 0.30)$, respectively.}
  \label{fig:decay-curves4}
\end{figure*}
\begin{equation}
  f(r)
  \;=\;
  0.1(r-1)\,\frac{\Lambda_3 K_\varepsilon'}{K_\varepsilon}
  +\frac12\left[0.1(r-1)\right]^2
   \frac{\Lambda_3^2 K_\varepsilon''}{K_\varepsilon},
  \label{eq:f-def}
\end{equation}
The logarithmic derivatives that appear in eq.~\eqref{eq:f-def} are obtained by direct differentiation of the defining expression of eq.~\eqref{eq:Keps}.  They admit the closed forms
\begin{align}
  A(\Lambda)
  \equiv 
  \frac{\Lambda\,K_\varepsilon'}{K_\varepsilon}=-\frac{4\Lambda\left(3\Lambda+2\sinh 2\Lambda -\Lambda\cosh 2\Lambda \right)} {4\Lambda\sinh 2\Lambda+\cosh 4\Lambda-1},
  \label{eq:A}\\[4pt]
  B(\Lambda)
  \equiv 
  \frac{\Lambda^2 K_\varepsilon''}{K_\varepsilon} =
  \Lambda A'(\Lambda)+A^2(\Lambda)-A(\Lambda) \,\, .
  \label{eq:B}
\end{align}
Consequently the full second-order expression is
\begin{equation}
  f(r)
  \;=\;
  \frac{(r-1)}{10}\,A(\Lambda_3)
  +\frac{(r-1)^2}{200}
   \left[\Lambda_3 A'(\Lambda_3)+A^2(\Lambda_3)-A(\Lambda_3) \right].
  \label{eq:f-full}
\end{equation}
For conditions of interest, namely the water depth regime that leads to the strongest extreme wave field modulation and amplification \citep{Mendes2021b}, we use $\Lambda_3\gtrsim 1/2$ without loss of generality. We can conservatively approximate the function through the second-order correction,
\begin{equation}
  f(r)
  \;\approx\;
  f_0 (r)
  +0.015\,(r-1)^2 \,\, , \,\,  f_0(r)
  \;=\;
  -0.12\,(r-1) \, .
  \label{eq:f-r}
\end{equation}
and the kurtosis damping coefficient reduces to,
\begin{equation}
\mathscr{U}= \frac{\left[ 1+f(r) \right]^{2}}{\mathscr{H}^2} \approx
  \left[  \frac{1 - 0.11(r-1)}{1 + 0.10(r-1)}  \right]^2  \, .
  \label{eq:Deps}
\end{equation}
Under circumstances where the excess kurtosis itself may be negative ($\kappa_4 < 3$), the best measure of damping has to include the Gaussian background (absolute). Thus, the ratio that appears in comparisons with the measured fourth moment is:
\begin{equation}
  \mathscr{U}^{\dagger} \equiv \frac{3+\mu_{4,\mathrm{eff}}}{3+\mu_4}
  \;=\;
  \frac{3+\mathscr{U} \,\mu_4}{3+\mu_4}.
  \label{eq:mu4-ratio}
\end{equation}
In \jfm{figure} \ref{fig:decay-curves} we observe the theoretical model for the effective shoaling coefficient, whereas \jfm{figure} \ref{fig:decay-curves2} depicts the \x{approximated} model for the absolute kurtosis damping coefficient $\mathscr{U}^{\dagger}$ varying with $r$ and relative water depth while fixing the wave steepness. Note that when $\mu_4$ is small $\mathscr{U}^{\dagger}$ is close to unity, which justifies our choice of experimental runs in \jfm{table} \ref{tab:1}: to analyze the effect of permeability on extreme wave statistics conclusively, the excess kurtosis over the smooth shallow water depth must be designed in such a way that $\mu_4 \gtrsim 1$. Since $r \sim 2$ for all depth transition scenarios (see \jfm{table} \ref{tab:1}), the damping coefficient is of the order of $\mathscr{U} = (1- 0.11)^2/(1+0.10)^2 \approx 2/3$, and as such, the decay in absolute kurtosis is of the order of $\mathscr{U}^{\dagger} \sim 0.9$, but reaching a lower values of $\mathscr{U}^{\dagger} \sim 0.8$ for extremely high excess kurtosis, such as $\mu_4 \approx 2$ in \citet{Mendes2026energetics}.
\begin{figure*}
\includegraphics[width=0.95\textwidth]{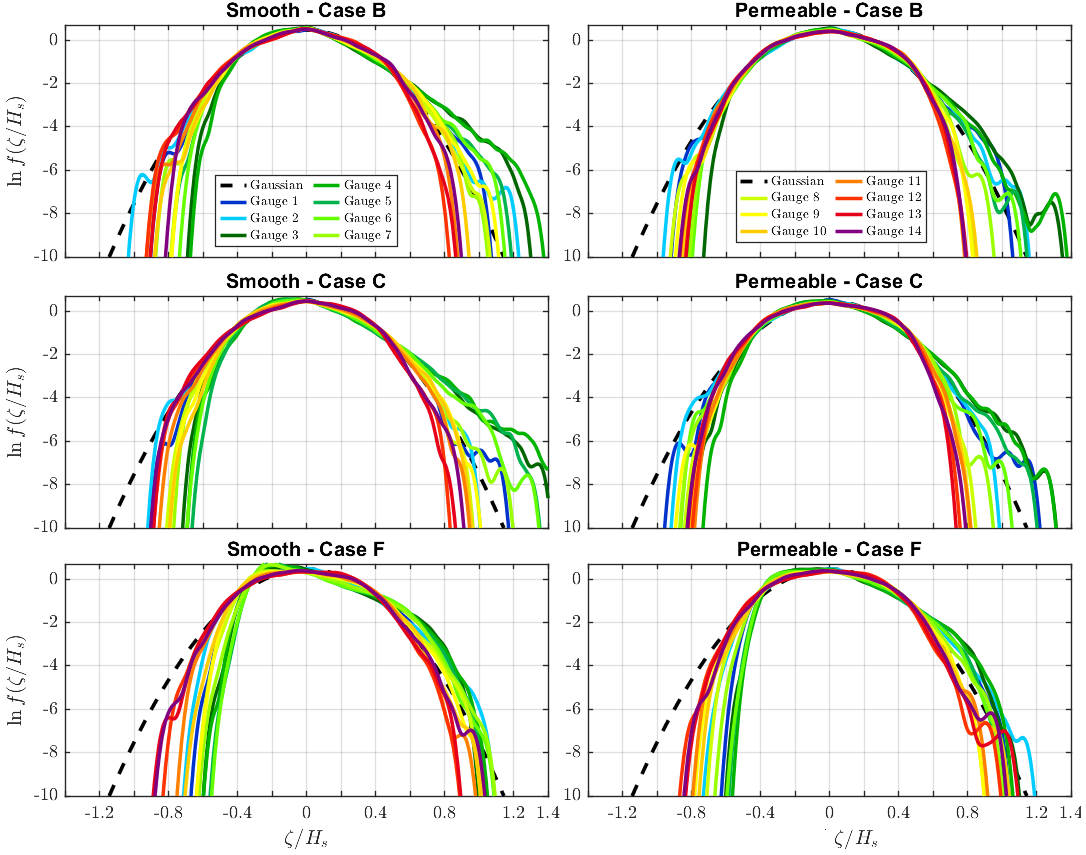}
\caption{Spatial evolution of the logarithmic probability density of normalized free-surface elevation, $\ln f(\zeta/H_s)$, for cases B (top), C (middle), and F (bottom). The left panels correspond to smooth steps and the right panels to permeable steps. Coloured curves represent gauges G1–G14, and the black dashed curves indicate the Gaussian reference distribution. The distributions reveal the development of positive skewness and enhanced crest tails following the abrupt depth transition, together with their modification by permeability. The contrast between the configurations depends on incident wave steepness and becomes less pronounced as depth-induced breaking dominates.}
\label{fig:surf2}
\end{figure*}
\begin{figure*}
\includegraphics[width=0.9\textwidth]{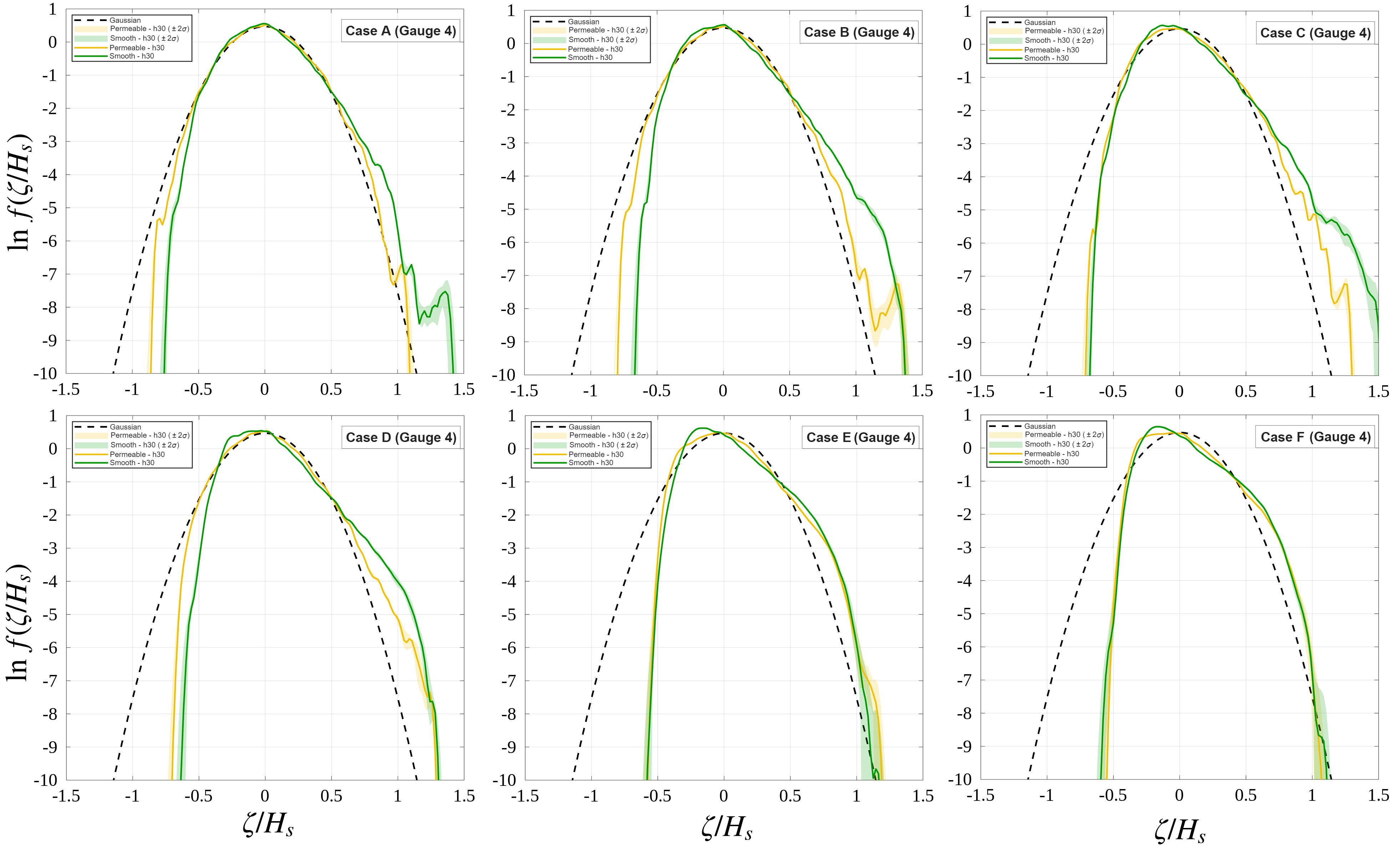}
\caption{Comparison of the logarithmic probability density of normalized free-surface elevation, $\ln f(\zeta/H_s)$, between smooth (green) and permeable (orange) steps at gauge G4 for cases A–F, with offshore water depth $h_1=0.30 \, \mathrm{m}$. Shaded regions indicate the corresponding $\pm2\sigma$ envelopes, while the black dashed curves represent the Gaussian reference distribution. Permeability suppresses the enhanced positive-elevation tail generated by the abrupt depth transition, with the strongest differences occurring under mildly nonlinear conditions. The distinction diminishes for the steepest cases, where wave breaking increasingly controls the surface-elevation statistics.}
\label{fig:surf1}
\end{figure*}
\begin{figure*}
\centering
\includegraphics[width=0.87\textwidth]{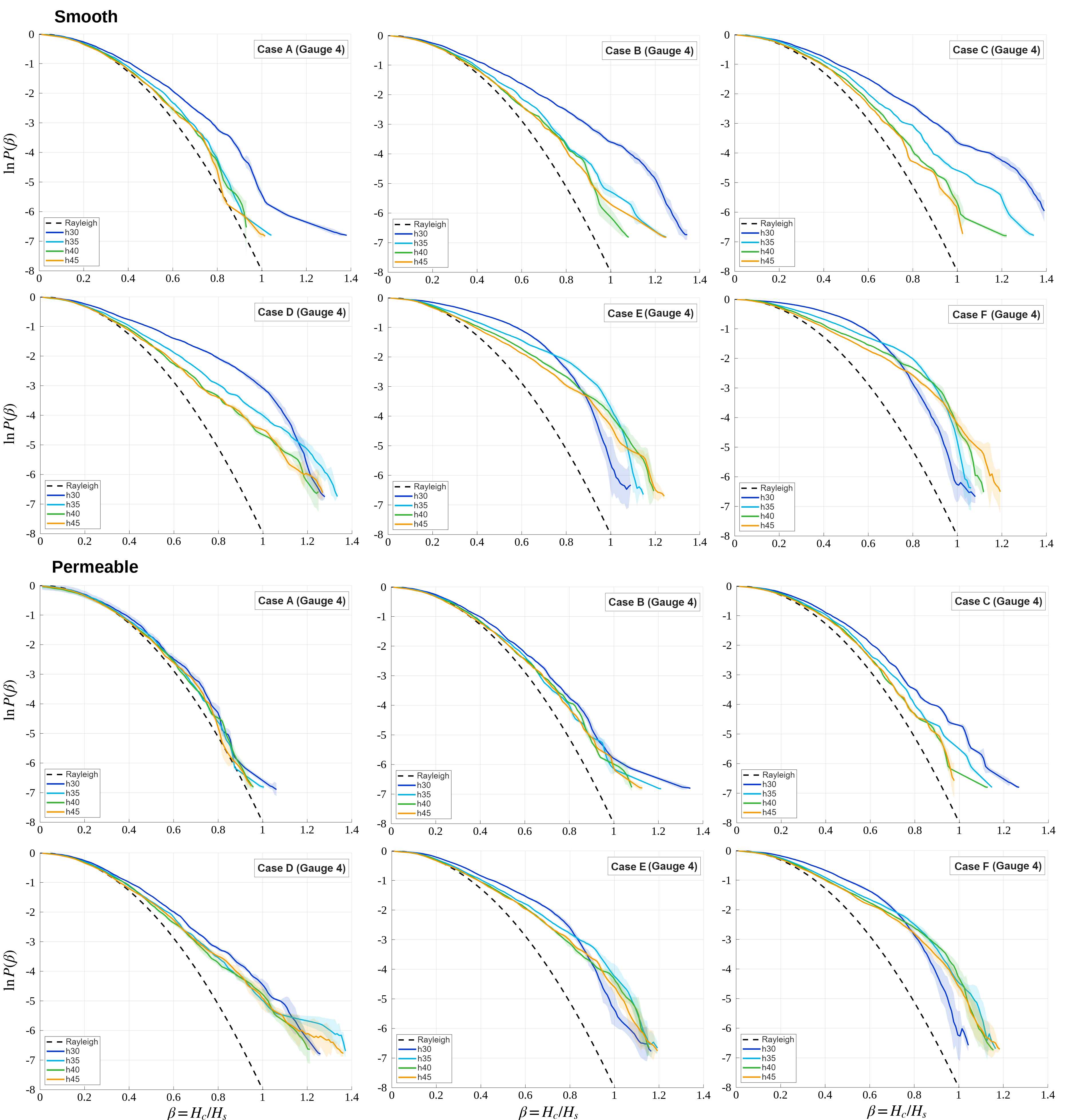}
\caption{Exceedance probabilities of normalized wave crest heights $\beta=H_c/H_s$, expressed on a logarithmic scale, at gauge G4 for experimental cases A–F. The upper two rows correspond to smooth (impermeable) steps, whereas the lower two rows represent permeable steps. Different colours indicate offshore water depths $h_1=(0.30,0.35,0.40,0.45) \,\mathrm{m}$, and the black dashed curves represent the Rayleigh reference distribution.}
\label{fig:crest1}
\end{figure*}

Using eq.~(\ref{eq:mendes32}) with the leading-order excess kurtosis $\mu_4 = 20\pi^2\,(\varepsilon/kh)^2$, we rewrite the ratio as
\begin{equation}
\mathscr{P}_i
\equiv
\frac{\mathbb{P}_{\alpha,\mu_4}}{\mathbb{P}_\alpha}
=
1 + 20\pi^2\left(\frac{\varepsilon_i}{\Lambda_i}\right)^2 \mathfrak{F}(\alpha) \, ,
\label{eq:Pi}
\end{equation}
where the factor depending only on the normalized height is
\begin{equation}
\mathfrak{F}(\alpha) = \frac{\alpha^2}{32}\left(10\alpha^4 - 14\alpha^2 - 31\right) \,\, , \,\, \forall \alpha \gtrsim 2.0 \, .
\label{eq:falpha}
\end{equation}
The probability-ratio correction due to the perforations is therefore (plotted in \jfm{figure} \ref{fig:decay-curves4} with fixed $\alpha = 2$):

\begin{figure*}
\includegraphics[width=0.95\textwidth]{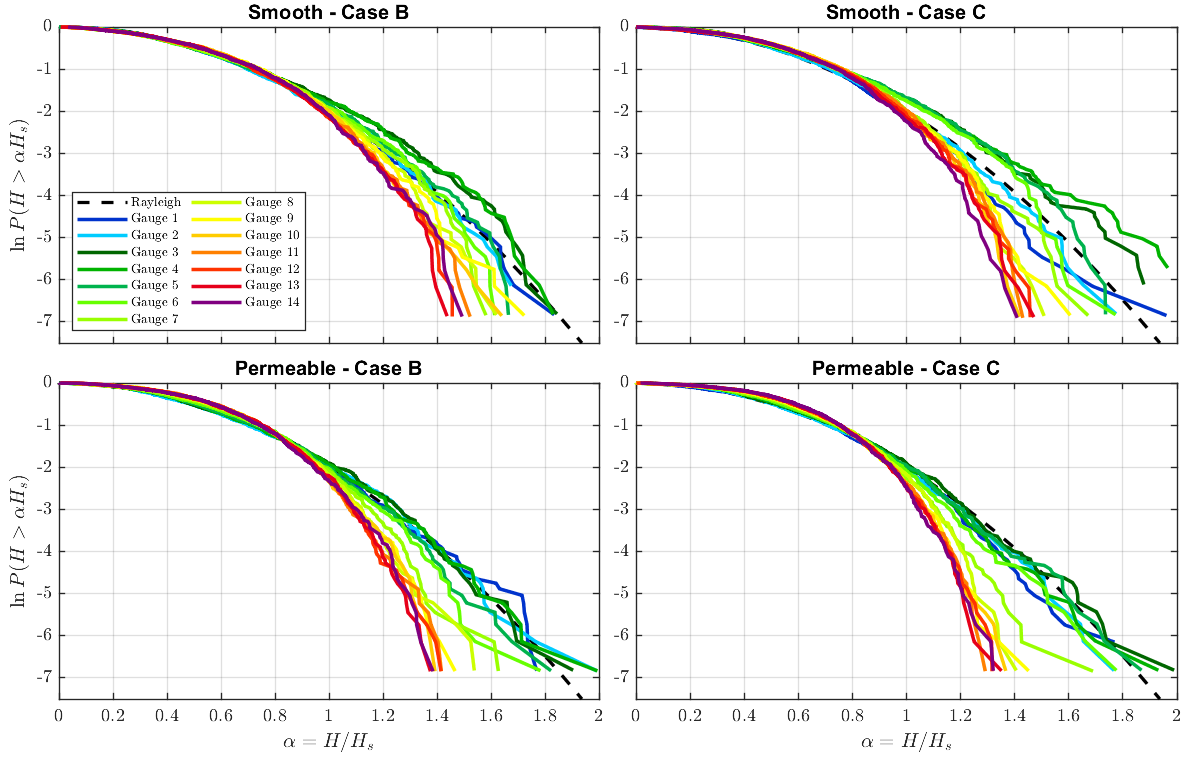}
\caption{Spatial evolution of wave-height exceedance probabilities $\ln P(H>\alpha H_s)$, where $\alpha=H/H_s$, for cases B (left) and C (right). The upper panels correspond to smooth steps and the lower panels to permeable steps. Coloured curves represent measurements at gauges G1–G14, while the black dashed line denotes the narrow-band Rayleigh prediction, $\ln P=-2\alpha^2$. The smooth configurations exhibit enhanced probabilities of large waves near the abrupt depth transition, particularly in case C, whereas permeability reduces this amplification and brings the distributions closer to the Rayleigh reference.}
\label{fig:probalpha1}
\end{figure*}

\begin{figure*}
\includegraphics[width=0.97\textwidth]{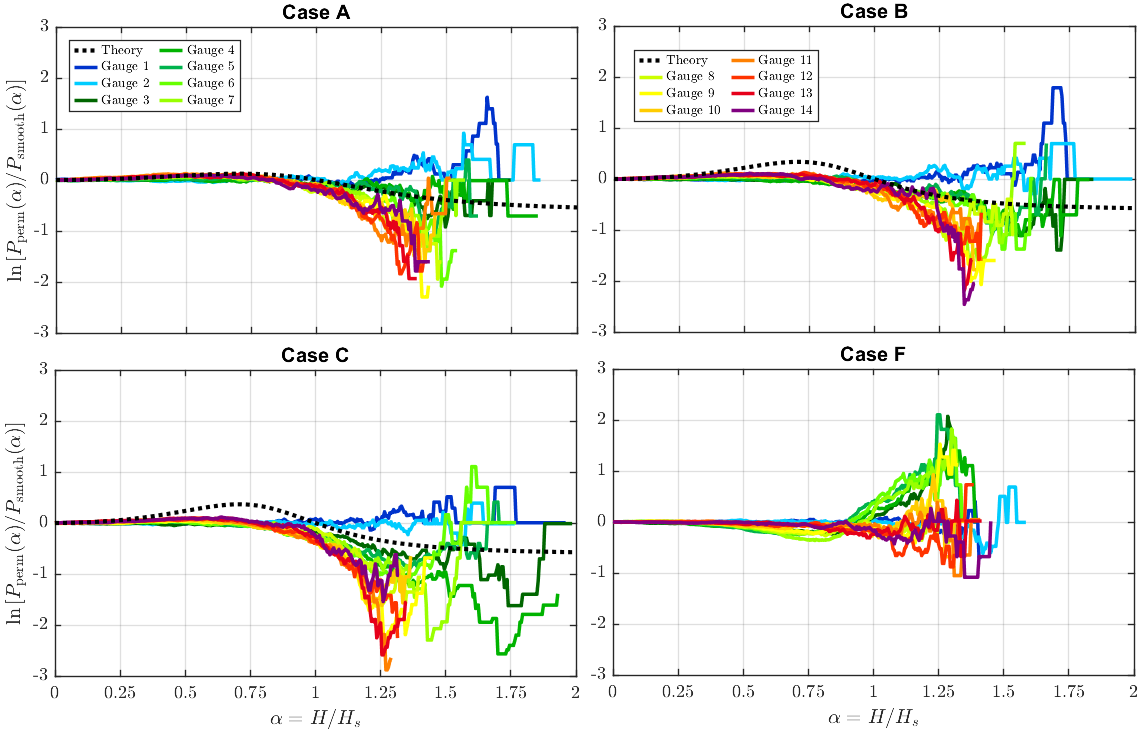}
\caption{Natural log of the ratio of effective (permeable) and shallow water (smooth) exceedance probability amplification as a function of normalized height $\alpha$ and gauge location, for cases A-C (dispersive) and one case with wave breaking (F). The dotted line shows the nonlinear theory for this ratio, namely eq.~(\ref{eq:P-ratio2}), which is not applicable to case F.}
\label{fig:probalpha2}
\end{figure*}
\begin{equation}
\frac{\mathscr{P}_{\mathrm{eff}} (\alpha)}{\mathscr{P}_3 (\alpha)} =
\frac{1 + \mu_{4,\mathrm{eff}}\,\mathfrak{F}(\alpha)}{1 + \mu_{4,3}\,\mathfrak{F}(\alpha)} \,\, .
\label{eq:P-ratio}
\end{equation}
Nonetheless, given the lower bound on $\alpha$ for the accuracy of eq.~(\ref{eq:mendes32}), were the ratio of probabilities $\mathscr{P}_{\mathrm{eff}} (\alpha)/\mathscr{P}_3 (\alpha)$ to be studied as a function of a monotonically growing normalized height $\alpha \in [0,3]$, the better estimate for $\alpha \gtrsim 1$ that avoids singularities is computed with a further Taylor expansion on eq.~(\ref{eq:Deps}),
\begin{eqnarray}
\frac{\mathscr{P}_{\mathrm{eff}} (\alpha)}{\mathscr{P}_3 (\alpha)} \approx   \frac{1 + 10\pi^2 \left(\frac{\varepsilon_3}{\Lambda_3}\right)^2 \alpha^2 \left(\alpha^2 - 1\right) \left[1 - \frac{(r-1)}{5}\right]^2}{1+ 10\pi^2 \left(\frac{\varepsilon_3}{\Lambda_3}\right)^2 \alpha^2 \left(\alpha^2 - 1\right)} \,\, ,
\label{eq:P-ratio2}
\end{eqnarray}
where we have used the \citet{BMendes2020} renormalized expression for $\mathscr{P} (\alpha) \approx 1 + \mu_4 \, \alpha^2 \left(\alpha^2 - 1\right) /2 $ based on eqs. 20-21 and 24 of \citet{Mori2002b}. \x{Here $\alpha$ denotes the local measure, such that for the perforated case we use the corresponding value for $H_s$.} Notably, all the theoretical models developed in this section are not applicable to wave breaking, since the kurtosis takes a very cumbersome form even in the smooth shallow bed regime, see \citet{Mendes2026energetics} for a review.

\section{Experimental Results}

\begin{figure*}
\includegraphics[width=0.95\textwidth]{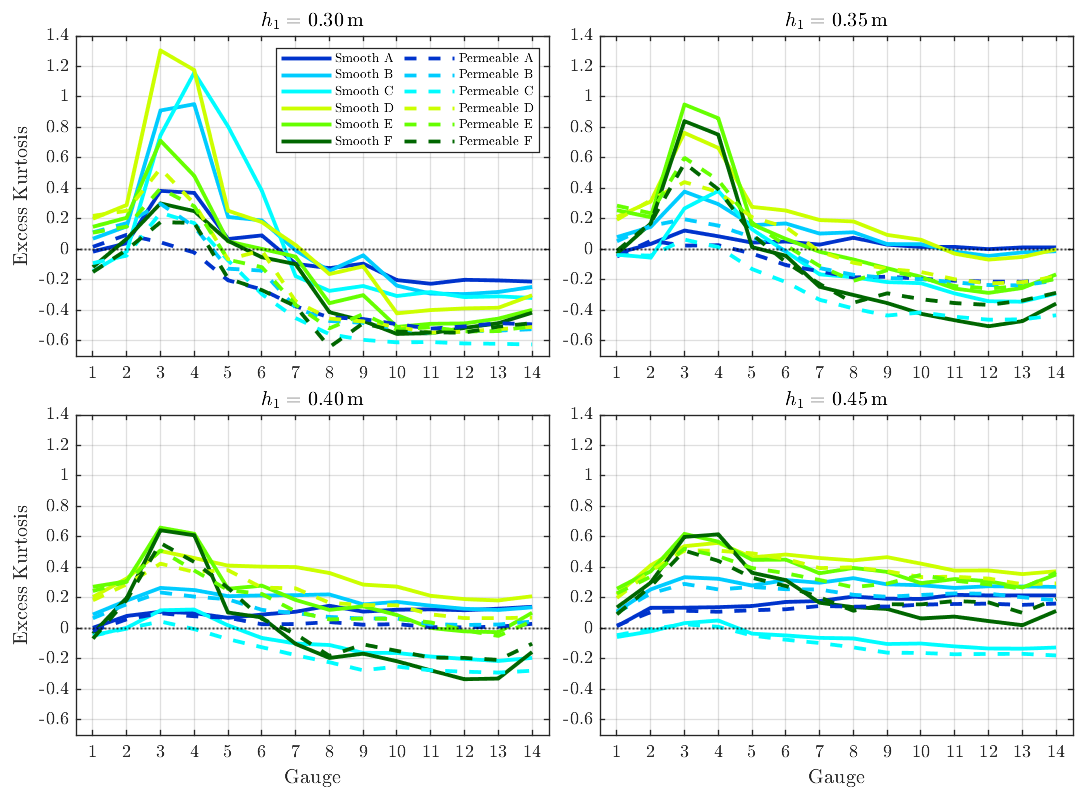}
\caption{Spatial variability in excess kurtosis of the surface elevation $\mu_4 (\zeta)$ for cases A-F, including variations in water depth and permeability.}
\label{fig:kurtX}
\end{figure*}
\begin{figure*}
\includegraphics[width=0.95\textwidth]{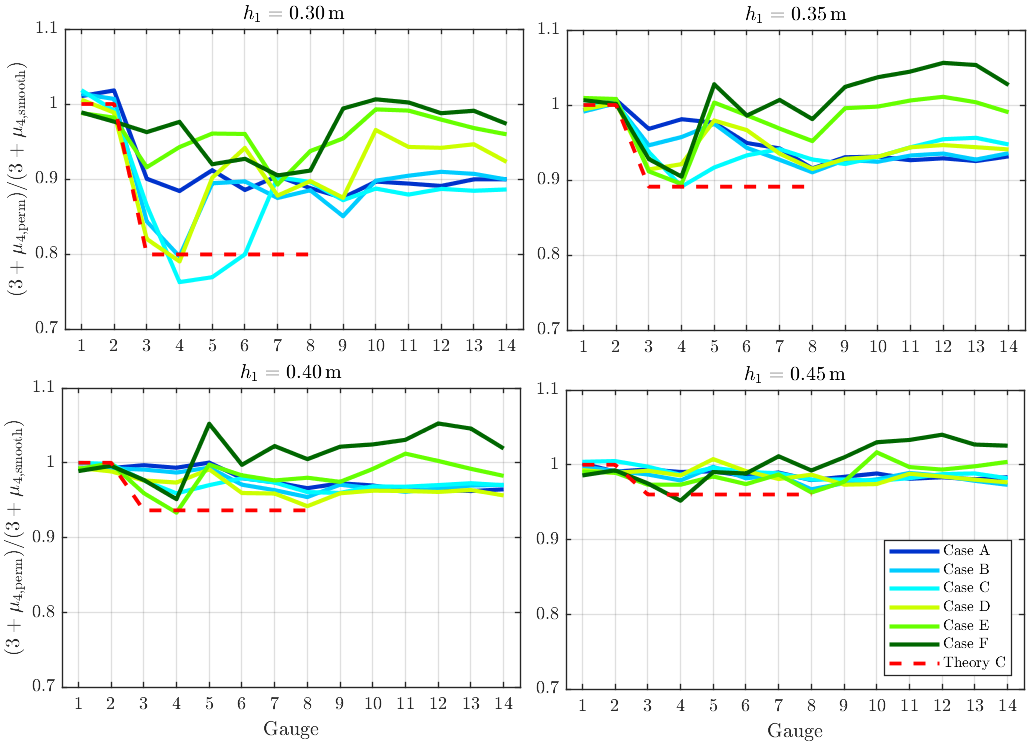}
\caption{Spatial variability of the permeable-to-smooth ratio of kurtosis $(3+\mu_4)$ of the surface elevation for all cases. The red dashed line depicts the theoretical model of eqs.~(\ref{eq:Deps}-\ref{eq:mu4-ratio}) for case C, a representative mildly nonlinear configuration exhibiting pronounced excess-kurtosis amplification, since it applies to the region within one wavelength from the start of the ADT.}
\label{fig:kurratio}
\end{figure*}
The modification of extreme-wave statistics by permeability cannot be inferred solely from the attenuation of the significant wave height $H_s$ observed in \jfm{figure} \ref{fig:KpHsALLplots}. As illustrated in \jfm{figure} \ref{fig:timeseries}, the mildly nonlinear case C exhibits a pronounced amplification of individual waves immediately downstream of the smooth abrupt depth transition (ADT), which is substantially reduced by perforation, despite comparatively modest changes in $H_s$. This behaviour is consistent with previous investigations showing that abrupt bathymetric transitions generate local maxima in excess kurtosis on the shallow side, accompanied by enhanced probabilities of large waves \citep{Trulsen2012,Trulsen2020,Bolles2019,Mendes2023,Zhang2024}. \jfm{Figure} \ref{fig:surf2} illustrates these departures from Gaussianity \x{(see \jfm{figure} \ref{fig:kurtX} also)}, occurring predominantly near gauges G3--G4, with the strongest amplification at $h_1=0.30\,\mathrm{m}$ occurring in cases C and D, where the smooth configurations reach excess kurtosis $\mu_4\approx1.2$--$1.3$. In contrast, the corresponding permeable configurations exhibit substantially smaller peaks, generally $\mu_4\lesssim0.5$, demonstrating that permeability suppresses the higher-order statistical amplification considerably more strongly than the reduction in $H_s$ alone would suggest. This behaviour is consistent with the effective-depth theory developed in \jfm{section} \ref{sec:heff}, in which the additional water volume accessible through the perforations increases the effective local depth and reduces the steepness-dependent contribution to excess kurtosis. The resulting damping coefficient $\mathscr{U}$, and its extension $\mathscr{U}^{\dagger}$ to the total fourth moment, provide a theoretical interpretation of the observed reductions, as compared with the measurements in \jfm{figure} \ref{fig:kurratio}. As incident steepness increases toward cases E and F, however, depth-induced breaking becomes increasingly important, as illustrated by the disappearance of large incident waves after crossing the step in \jfm{figure} \ref{fig:timeseries}. Consequently, positive kurtosis maxima can persist over both smooth and permeable configurations, while the relative suppression attributable to perforation generally weakens. This behaviour contrasts with the increasing suppression predicted by the non-breaking effective-depth model at larger steepness and indicates the growing importance of breaking-induced redistribution of the wave statistics \citep{Mendes2026energetics}. Farther downstream, excess kurtosis becomes negative in several configurations, particularly at smaller water depths, reflecting statistical evolution beyond the local amplification region that is not captured by the present effective-depth approximation. Overall, permeability modifies the upper tail of the wave distribution disproportionately to its effect on $H_s$, supporting the theoretical connection between excess kurtosis and large-wave exceedance probabilities established in \jfm{section} \ref{sec:heff}.

The spatial evolution shown in \jfm{figure} \ref{fig:surf2} confirms that the non-Gaussian amplification generated by the abrupt transition is localized rather than uniformly distributed along the shallow platform. For the smooth configurations of cases B and C, the gauges immediately following the transition develop the broadest positive-elevation tails, whereas the distributions progressively evolve downstream as the locally generated amplification decays. The corresponding permeable configurations exhibit a smaller spreading of the positive tails and a weaker departure from the Gaussian reference, demonstrating that the perforations suppress the initial statistical amplification produced by the depth change. This distinction is especially apparent for case C. In contrast, the smooth and permeable distributions for the breaking case F are substantially more similar, indicating that the relative influence of permeability diminishes once depth-induced breaking provides the dominant mechanism controlling the upper tail.
The corresponding free-surface probability densities in \jfm{figure} \ref{fig:surf1} demonstrate that permeability modifies the shape of the distribution rather than simply rescaling its variance. For the smooth configuration, the abrupt depth transition produces an increasingly extended positive-elevation tail from the weakly nonlinear cases toward the more nonlinear conditions, indicating enhanced positive skewness and an increased occurrence of large crests. At the same gauge, the permeable distributions generally exhibit a reduced positive tail and remain closer to the Gaussian reference, with the clearest separation between smooth and permeable conditions occurring for the intermediate cases B--D. Case A remains comparatively close to Gaussian in both configurations, whereas for cases E and F the two distributions approach one another as depth-induced breaking increasingly governs the largest surface elevations. This behaviour is consistent with permeability being most effective before the wave field becomes strongly breaking-limited.

The crest-height exceedance probabilities in \jfm{figure} \ref{fig:crest1} show directly how the abrupt depth transition modifies the upper tail of the wave field and how this response is altered by permeability. For the smooth step, the shallower configurations generally exhibit the strongest departure from the Rayleigh reference, with the probability of large normalized crests increasing as the waves propagate into the shallow region. This enhancement is most evident for the mildly to strongly nonlinear cases before depth-induced breaking becomes dominant. Introducing permeability reduces the upper-tail amplification and brings the crest distributions closer to the Rayleigh reference, particularly for the shallower water depths. The difference between the smooth and permeable configurations becomes less pronounced for cases E and F, consistent with the increasing importance of wave breaking relative to permeability-induced modification of the wave statistics.

The wave-height exceedance probabilities in \jfm{figure}~\ref{fig:probalpha1} provide the corresponding description in terms of individual wave heights. For the smooth configurations, both cases B and C develop probabilities above the narrow-band Rayleigh prediction in the upper tail, with the largest enhancement associated with gauges located shortly downstream of the abrupt transition. The effect is particularly pronounced for case C, for which a clear separation develops between the gauge-dependent exceedance curves. Permeability shifts these upper-tail distributions toward lower exceedance probabilities and considerably reduces the spatial amplification, bringing the measurements closer to the Rayleigh reference. The result therefore shows that the effect of the perforations extends beyond the comparatively modest reduction in $H_s$: permeability directly reduces the relative occurrence of unusually large individual waves generated by the abrupt depth transition.

The permeability effect is isolated more directly in \jfm{figure}~\ref{fig:probalpha2}, where a value of zero indicates identical exceedance-probability amplification for the permeable and smooth configurations, while negative values (of the log) indicate suppression by permeability. For the non-breaking cases A--C, the ratio remains comparatively close to zero at small normalized wave heights but becomes predominantly negative as $\alpha$ increases, demonstrating that the effect of permeability becomes progressively more important toward the upper tail. The strongest reductions occur around the first gauges on the shallow platform, where the abrupt-transition-induced amplification is largest. The nonlinear prediction of eq.~(\ref{eq:P-ratio2}) reproduces the expected suppression for these dispersive cases, although the experimental ratios become increasingly scattered at the largest values of $\alpha$, where observations are necessarily sparse. Case F behaves differently, with both positive and negative excursions depending on gauge position; this is consistent with the breakdown of the non-breaking theoretical assumptions once depth-induced breaking controls the wave statistics.

The excess-kurtosis evolution in \jfm{figure}~\ref{fig:kurtX} condenses the changes observed in the complete probability distributions into a single higher-order statistic. For the smooth configuration, a pronounced local maximum develops around gauges G3--G4 immediately after the abrupt transition, with the largest values occurring for the shallowest configuration, $h_1=0.30\,\mathrm{m}$. The magnitude of this peak decreases systematically as the water depth increases and the depth contrast across the step becomes smaller. Permeability substantially suppresses the local kurtosis maximum, particularly for the shallower and mildly nonlinear cases, and several permeable curves subsequently approach zero or become negative farther downstream. The contrast between smooth and permeable conditions becomes smaller for the steepest cases, for which breaking already limits the growth of positive excess kurtosis. The results therefore identify the first few gauges atop the step as the region in which permeability produces its strongest modification of the non-Gaussian wave statistics.

Finally, \jfm{figure}~\ref{fig:kurratio} permits a direct comparison between the measured permeability-induced reduction in total kurtosis and the effective-depth model developed in section~\ref{sec:heff}. The ratio remains close to unity at gauges G1--G2 because these gauges are located upstream of the perforated shallow platform and therefore experience no effective-depth correction. Immediately after the transition the measured ratio falls below unity, with the strongest reduction occurring for $h_1=0.30\,\mathrm{m}$ and progressively weaker suppression as the offshore depth increases toward $h_1=0.45\,\mathrm{m}$. This systematic depth dependence is reproduced by the theoretical prediction for case C: increasing the shallow-side depth reduces the relative change from $h_3$ to $h_{\mathrm{eff}}$ and consequently drives $\mathscr{U}^{\dagger}$ toward unity. The agreement is most relevant over gauges G3--G8, where the local effective-depth approximation is intended to apply. Farther downstream, departures from the red dashed prediction are expected because the model does not describe the subsequent spatial redistribution of the spectrum, cumulative dissipation, or wave breaking.

The depth dependence is particularly clear in the measured permeable-to-smooth total-kurtosis ratio in \jfm{figure}~\ref{fig:kurratio}. For the shallower configurations the ratio drops substantially below unity immediately after the transition, whereas the decrease is progressively weaker as $h_1$ and $h_3$ increase. This behaviour agrees qualitatively with the effective-depth construction $h_{\mathrm{eff}}=(1-\varphi)h_3+\varphi h_1$ in eq.~(\ref{eq:heff}) and the damping coefficient $\mathscr{U}^{\dagger}$ in eqs.~(\ref{eq:Deps})--(\ref{eq:mu4-ratio}). The red dashed prediction for case C in \jfm{figure}~\ref{fig:kurratio} reproduces the direction and approximate depth dependence of the local reduction, particularly at the first gauges on the platform. Its interpretation should remain local, however: the theory assumes that the dominant adjustment occurs within roughly one wavelength of the abrupt depth transition and does not predict the subsequent recovery or reversal of the measured ratios farther downstream. The theoretical parameter dependence in \jfm{figure}~\ref{fig:decay-curves2} is therefore best interpreted as the non-breaking response of the idealized effective-depth model, rather than a prediction of the complete spatial evolution.

\section{Discussion }
\label{sec:discussion}

The observations suggest that permeability and wave breaking act through partly competing mechanisms. In non-breaking and mildly nonlinear conditions, the abrupt transition promotes local steepness growth and positive excess-kurtosis amplification, while the perforations provide an additional flow path and can introduce hydraulic dissipation. The effective-depth model represents the geometric consequence of this additional accessible water volume, but it does not independently resolve the pressure loss, reflected energy or turbulent flow through the openings. The measured suppression of the positive-kurtosis peak and of large-wave exceedance is therefore consistent with a modified nonlinear wave transformation, but the present measurements cannot uniquely separate effective-depth effects from hydraulic dissipation.

As the incident steepness increases towards cases E and F, depth-induced breaking becomes more important. The time series in \jfm{figure}~\ref{fig:timeseries} illustrate the loss of a large incident wave after the transition in case E, while \jfm{figures}~\ref{fig:surf2}, \ref{fig:surf1} and \ref{fig:crest1} show a reduced contrast between the smooth and permeable probability distributions in the more strongly breaking cases. These two seemingly unconnected events are the consequence of strong wave breaking: at the smooth surface, the significant wave height and upper tail heights ($\alpha \gtrsim 2$) are mitigated due to breaking \citep{Karmpadakis2022,Mendes2026energetics}, while over the perforated one large waves are likely not to break due to the permeability that increases relative depth and decreases steepness. In other words, over a permeable ADT Miche's limit \citep{Miche1944} is statistically less attainable, and thus, fewer waves will undergo breaking. Since we have two forms of dissipation (breaking and permeability), the permeable ADT sort of competes with the breaking dissipation, as it reduces the intensity of the latter and thus provides a significantly higher exceedance probability of wave heights than in a wave field restricted to one form of dissipation (breaking), see \jfm{figure}~\ref{fig:probalpha2} case F. Wave breaking is a form of dissipation for both ordinary and extreme waves, but even more so for the latter: as seen in \jfm{figure}~\ref{fig:timeseries}, all waves in the permeable case are either equal or slightly smaller than in the smooth case at Gauge G1 for cases C and E, whereas at gauge G4 some large waves of the permeable condition exceed those of the smooth one, demonstrating again that two forms of dissipation will compete and thus cancel each other, in such a way that there is a halt in the statistical wave damping due to permeability effects. This competition also offers a possible explanation for the non-monotonic permeable-to-smooth steepness ratios in \jfm{figure}~\ref{fig:KpHsALLplots} and the local recovery above unity of some total-kurtosis ratios in \jfm{figure}~\ref{fig:kurratio}. However, note that the above-unity ratios happen at different gauge locations, typically early on for the wave steepness while at later gauges for the excess kurtosis. Dissipation at the openings may reduce the incident wave height before the breaking limit is reached and thereby delay or weaken subsequent breaking in the permeable configuration. Conversely, the smooth step can experience stronger breaking-induced losses downstream.

These combined measurements establish that the effect of permeability cannot be assessed from the significant wave height $H_s$ alone. Although changes in $H_s$ and wave steepness are visible in \jfm{figure}~\ref{fig:KpHsALLplots}, the largest distinctions in non-Gaussian statistics between the smooth and permeable steps, for example measured by excess kurtosis decay, are not necessarily synchronized with the decay in significant wave height. This highlights that the physics of shoaling strongly depends on the relative water depth $k_p h$; otherwise, the results of \jfm{figure}~\ref{fig:kurratio} would tend to be similar to those of \jfm{figure}~\ref{fig:KpHsALLplots}. Moreover, if all waves suffered from a re-scaling in the exact manner that the significant wave height is reduced, there would be no difference in normalized distributions, e.g. probability densities of $\alpha = H/H_s$ or $\beta = H_c/H_s$. The spatial surface-elevation distributions in \jfm{figure}~\ref{fig:surf2} and their direct comparison at gauge G4 in \jfm{figure}~\ref{fig:surf1} reveal a reduction in the positive-elevation tail. The corresponding crest-height and wave-height exceedance probabilities in \jfm{figures}~\ref{fig:crest1} and \ref{fig:probalpha1} show a reduced occurrence of unusually large normalized waves. These differences are consistent with the localized decrease in excess kurtosis near gauges G3--G4 shown in \jfm{figure}~\ref{fig:kurtX}. Thus, perforation alters the shape of the wave-height and surface-elevation distributions, rather than merely rescaling their variance. Therefore, our results suggest that damping of mean variables for the surface elevation is not uniformly applied to all waves. In other words, the decay for waves is typically measured for $\alpha = 1$ alone, while here we demonstrate the relevance of computing the decay further down the tail.

Furthermore, a comparison of \jfm{figures}~\ref{fig:KpHsALLplots} and \ref{fig:kurratio} reveals that the downstream decay for the separation between smooth and permeable configurations of wave steepness $k_pH_s$, which on the horizontal shallow platform primarily reflects the attenuation of $H_s$, is accompanied by a considerably stronger reduction in permeable-to-smooth excess kurtosis $\mu_4$ between gauges G3-G5 for $h_1 = 0.30$ m and for almost all cases, with a similar decay for both steepness and kurtosis only in case A (linear waves). Conversely, after the location of the peak in kurtosis, the tables are turned: now the decay in wave steepness due to permeability is much stronger than that of kurtosis, except for the strongly breaking case F. These findings support that knowing the decay in significant wave height due to permeability is not sufficient to understand extreme waves or their statistics.

Finally, the purpose of the present effective theory is not to predict the
absolute magnitude of excess kurtosis, for which more elaborate
finite-amplitude formulations are available
\citep{Mendes2026energetics}, but rather to estimate its relative
attenuation and the corresponding reduction in large-wave
exceedance probabilities as functions of wave steepness,
relative water depth and depth contrast. Nevertheless, the
absolute magnitude of excess kurtosis over the perforated step
can be estimated by multiplying the excess kurtosis of the
corresponding impermeable configuration, obtained either
experimentally or through a more comprehensive theoretical
formulation, by the proposed damping coefficient. The present
model is deliberately constructed as a leading-order
approximation to assess whether the modification of the
effective mean water depth alone is sufficient to explain
the statistical damping observed experimentally.

\section{Conclusions}

This study investigated how a modest degree of permeability modifies the formation of large waves over an abrupt depth transition. Laboratory experiments were performed for irregular waves propagating over smooth and perforated submerged steps across a wide range of physical and relative depths, as well as incident wave steepnesses. Despite an open-area fraction of only approximately 10\%, the perforations produced a pronounced modification of the higher-order wave statistics. The perforations do not merely reduce the overall wave amplitude: they also modify the nonlinear transformation induced by the abrupt depth change. Consequently, the changes in excess kurtosis and large-wave exceedance probabilities do not necessarily scale with the attenuation of $H_s$, and their spatial evolution can differ substantially from that of the significant wave height.

The physical interpretation involves two competing mechanisms. Before substantial breaking develops, the additional water volume accessible through the perforations can be represented by a larger effective depth, weakening the nonlinear amplification responsible
for the local excess-kurtosis maximum. This effect is most pronounced in relatively shallow, mildly nonlinear conditions. At larger incident steepness, however, depth-induced breaking increasingly limits the largest waves over the impermeable step, whereas
permeability may reduce local steepness sufficiently to delay or weaken breaking over the perforated step. Although both mechanisms contribute to energy dissipation, their effects on extreme-wave statistics are not necessarily additive: reducing breaking can
partly offset the suppression of large waves caused by permeability. This competition explains why the relative statistical influence of permeability diminishes as breaking becomes dominant, even though the perforations continue to modify the wave field.

To rationalise this behaviour, a volume-weighted effective depth was introduced to represent the additional water volume accessible through the perforations, then applied to the leading-order model for extreme wave statistics over an otherwise smooth ADT from the literature. When incorporated into the depth dependence of local steepness, this effective-depth description predicts a reduction in the excess kurtosis relative to an impermeable step and captures the observed tendency for the suppression to become stronger as the depth contrast increases. The model is intentionally a first-order homogenisation and does not resolve the detailed flow through individual openings, evanescent modes or additional viscous and turbulent losses. Nevertheless, its agreement with the observed trends suggests that part of the statistical response to permeability can be interpreted through the modification of the effective local depth and associated wave steepness.

These findings highlight the limitations of characterising permeable coastal structures solely through bulk measures such as significant wave height or transmission coefficients, since permeability can modify higher-order statistics and extreme-wave probabilities disproportionately to wave attenuation. Nevertheless, the proposed effective-depth model is a first-order approximation developed for a single open-area fraction of approximately 10\%. It neglects the detailed geometry and hydraulic resistance of individual perforations, evanescent modes, small-scale turbulence, and cumulative spectral evolution, while assuming only minor changes in wavenumber across the transition. Its applicability is therefore primarily restricted to non-breaking or weakly breaking conditions, since strong breaking introduces irreversible energy dissipation and harmonic redistribution that require a separate statistical description. Future work should extend the theory to finite-slope structures by incorporating spatially varying effective depths, nonlinear shoaling, reflection, and breaking, supported by additional experimental measurements. Such investigations should also systematically examine the influence of porosity and perforation geometry to identify an optimal open-area fraction that maximizes the suppression of extreme-wave statistics while accounting for potential trade-offs in wave transmission, reflection, structural loading, scour, and overall hydraulic performance.

\section{Acknowledgements} S. M. acknowledges support from the NTU start-up funds under grant 025629-00001.

\bibliography{bibliography}

\end{document}